\documentclass[11pt,a4paper]{article}
\usepackage[a4paper,margin=2.5cm]{geometry}
\usepackage[T1]{fontenc}
\usepackage{lmodern}
\usepackage{setspace}
\usepackage[numbers,sort&compress,square]{natbib}
\usepackage{pdfpages}
\usepackage[labelfont=bf]{caption}
\providecommand{\keywords}[1]{}

\usepackage{physics}
\usepackage{graphicx}% Include figure files
\graphicspath{{figures/}}
\usepackage{dcolumn}% Align table columns on decimal point
\usepackage{bm}% bold math
\usepackage{makecell}
\usepackage{array}
\usepackage{etoolbox}
\usepackage{float}
\usepackage{amsmath}

\usepackage[table]{xcolor}
\usepackage{amssymb}
\usepackage{hyperref}
\hypersetup{colorlinks=true, urlcolor=black, citecolor=blue, linkcolor=black}
\usepackage{comment}
\usepackage{booktabs}
\usepackage{subcaption}
\usepackage[normalem]{ulem} % 'normalem' preserves the default emphasis behavior
\usepackage{pgfplots}
\usepackage{placeins}
\pgfplotsset{compat=1.18}
\begin{document}

{\raggedright\hyphenpenalty=10000\exhyphenpenalty=10000\noindent\LARGE\bfseries Event-Anchored Arrival-Time Quantum Random Number Generation Using Correlated Photon Pairs\par}
\bigskip
\noindent Kaan Orhan$^{\dagger,\ddagger}$, K\"ubra Erturan$^{\ddagger}$, Emre \c{C}a\u{g}lar$^{\ddagger,\S}$, Can Onur \"Onc\"u$^{\dagger,\ddagger}$, Ozan Ar{\i}$^{\ddagger,*}$\par
\medskip
{\small\noindent $^{\dagger}$Department of Electrical and Electronics Engineering, Middle East Technical University, 06800 Ankara, T\"urkiye\\
$^{\ddagger}$Institute of Nuclear Sciences, Hacettepe University, 06800 Ankara, T\"urkiye\\
$^{\S}$Physics Engineering Department, Hacettepe University, 06800 Ankara, T\"urkiye\par
\smallskip
\noindent $^{*}$Corresponding author: ozanari@hacettepe.edu.tr\par}
\bigskip
\noindent\textbf{Keywords:} quantum random number generation, photon arrival-time statistics, spontaneous parametric down-conversion, detector dead time, coincidence-to-accidental ratio
\bigskip

\noindent\textbf{Abstract}\par\smallskip
\noindent Quantum random number generators (QRNGs) based on photon arrival times can reach high generation rates, but most existing schemes measure each arrival against an external periodic time base. Here, an event-anchored arrival-time QRNG is proposed in which the temporal reference is a random photon-pair detection from a spontaneous parametric down-conversion (SPDC) source; the arrival time of a later pair, taken modulo a fixed period from this anchor, forms the random output. A statistical model of dead-time-limited pair detection and temporal conditioning intervals derived from it suppress the distortion of the relative arrival times, so that raw 10-bit words are produced without a randomness extractor. With a continuous-wave-pumped periodically poled potassium titanyl phosphate crystal, the generator delivers 3.809 Mbps over 1 h of accumulated data, and its raw output passes the NIST SP 800-22 and Dieharder test suites except for one borderline result each. Under a trusted-device model, the min-entropy is at least 9.99 bits per word at 99\% confidence. At a pump power of 3.2 mW the rate is 8.281 Mbps, and a loss-corrected Monte Carlo projection gives about 15 Mbps. The coincidence-to-accidental ratio, obtained from the same time tags, allows in-line monitoring of the photon-pair source without additional hardware.

\section{Introduction}
Random number generation has risen in significance over the years, driven by its growing range of applications, including cryptographic protocols \cite{belkhirHybridQuantumAuthentication2026}, secure communication systems \cite{decurtoEnhancingCommunicationSecurity2024,zaidSecureResilientNetworks2023}, and cybersecurity applications \cite{luoRecentProgressQuantum2023}.  With growing interest in the field, efficiently meeting the increasing demand for random numbers has emerged as a significant challenge. While high generation rates can be readily achieved using pseudo-random number generators, the numbers produced by these methods lack true randomness, as their unpredictability ultimately stems from deterministic algorithms. Consequently, the security of pseudo-random number generators relies on computational assumptions rather than intrinsic randomness\cite{knuth2014art}. This limitation is addressed by true random number generators, in which randomness arises from intrinsically random physical processes. However, practical implementations remain susceptible to device-induced biases and often require additional post-processing to produce unbiased random numbers\cite{maQuantumRandomNumber2016}.

Among true random number generators, quantum random number generators (QRNGs) derive randomness from intrinsically unpredictable quantum measurements. Demonstrated approaches use vacuum fluctuations \cite{huangGaussianDistributedQuantumRandom2020,qiaoRealtimeVacuumstateQuantum2025,herrero-collantesQuantumRandomNumber2017,symulRealTimeDemonstration2011,avesaniSourcedeviceindependentHeterodynebasedQuantum2018,michelRealTimeSourceIndependentQuantum2019}, semi-device-independent prepare-and-measure protocols \cite{braskMegahertzRateSemiDeviceIndependentQuantum2017,wangProvablysecureQuantumRandomness2023,avesaniSemiDeviceIndependentHeterodyneBasedQuantum2021}, photocount statistics \cite{balyginQuantumRandomNumber2018}, single-photon entanglement \cite{leoneCertifiedQuantumRandomNumber2022}, frequency-division multiplexing \cite{liHighspeedQuantumRandomnumber2026b}, source phase fluctuations \cite{xuUltrafastQuantumRandom2012,huangPhaseFluctuationBased2020,marandiAllOpticalQuantumRandom2012,vijayadharanSagnacbasedArbitraryTimebin2025,marangonFastRobustQuantum2024,crampton2GbpsLowSWaPQuantum2025}, path encoding \cite{shafiMultibitQuantumRandom2023,kwonQuantumRandomNumber2009}, arrival-time encoding \cite{niePracticalFastQuantum2014,yanHighspeedQuantumrandomNumber2015,banerjeeExperimentalDemonstrationHighentropy2021,aggarwalUnpredictableUniformRandom2025,wangBiasFreeQuantumRandom2015,solisHowRandomAre2015b,waynePhotonArrivalTime2009,pewkhomEnhancedOnchipQuantum2025}, time-bin encoding \cite{zhangSimpleLowlatencyRealtime2021}, and simultaneous temporal and spatial photon detection \cite{wangEfficientQuantumRandom2025,naiDeviceindependentMegabitrateQuantum2025,naiBeamsplitterfreeHighBitrate2025}. Many implementations nevertheless require additional hardware, complex setups, or post-processing. Time-based QRNGs are attractive for their simplicity and high bit rates. Schemes encoding photon arrival times modulo a fixed period, set by an external clock \cite{niePracticalFastQuantum2014,aggarwalUnpredictableUniformRandom2025,wangBiasFreeQuantumRandom2015,banerjeeExperimentalDemonstrationHighentropy2021} or a common start time \cite{yanHighspeedQuantumrandomNumber2015}, achieve high rates, in some cases without post-processing \cite{yanHighspeedQuantumrandomNumber2015,wangBiasFreeQuantumRandom2015}, but rely on an external periodic reference that adds synchronization and trust assumptions. Schemes using inter-detection intervals \cite{waynePhotonArrivalTime2009,wayneLowbiasHighspeedQuantum2010,wahlUltrafastQuantumRandom2011} or a restartable clock \cite{stipcevicQuantumRandomNumber2007} need no external periodic reference, but their exponentially distributed intervals yield nonuniform raw outputs requiring flux shaping, post-processing, or fewer bits per detection. A QRNG that derives its timing reference from detected quantum events while yielding uniform raw words is therefore desirable.

This paper introduces an event-anchored arrival-time QRNG in which selected photon-pair detections define the temporal reference. Correlated photon pairs are generated by spontaneous parametric down-conversion (SPDC) in a 30-mm-long periodically poled potassium titanyl phosphate (PPKTP) crystal in a Sagnac interferometer. The time tagger records a continuous stream of timestamps with its internal clock. The randomly occurring pair detections provide temporal anchors without an external periodic signal. The arrival time of a later pair relative to this reference is taken modulo a fixed effective period $T_{\mathrm{eff}}$. This relative arrival time corresponds to the ``phase time'' of clock-referenced schemes \cite{yanHighspeedQuantumrandomNumber2015} and involves no optical phase. After event selection and temporal windowing, the relative arrival times are binned to yield raw words with low measured bias without a randomness extractor. The coincidence-to-accidental ratio (CAR), obtained from the same time tags, allows changes in multipair emission, background light, pump power, or coupling to be detected during generation without a separate characterization channel. For an adversary who knows all accidental coincidence times, the CAR gives the single-word guessing probability and a model-based estimate of the min-entropy extractable from long blocks. The estimate is 9.97 bits per 10-bit word at the nominal pump power and exceeds 9.5 bits per word at the three pump powers examined. Over the same range, the raw output statistics show no statistically significant dependence on the CAR. The generator is characterized on 1 h of data, accumulated in six 10-min acquisitions, through bit-bias analysis, statistical test suites, and a trusted-device min-entropy bound, at an increased pump power, and through an event-driven Monte Carlo analysis of the attainable rate.

\section{Theoretical Model}
Reliable operation of SPDC-based QRNGs requires multipair contributions to be sufficiently suppressed, as multiple pair-generation events can alter the photon statistics underlying the random number generation process. For type-II SPDC, the photon-pair number statistics within a single Schmidt mode follow a thermal distribution \cite{cohenMeasuringSchmidtNumber2023}, whereas the contribution of multiple independent Schmidt modes leads to a negative-binomial distribution. Operation in the low-gain regime with a mean pair number $\mu \ll 1$ suppresses multipair generation, while the presence of multiple Schmidt modes reduces thermal bunching and drives the overall pair-number statistics toward the Poissonian limit. Experimentally, the CAR compares the rate of coincidences from correlated photon pairs with the rate of accidental coincidences between uncorrelated detections. Because accidental coincidences grow with multipair emission, background counts, and the single-count rates, the CAR indicates how well the low-gain, pair-dominated condition assumed here is met; it describes the detected photon-pair stream and is not by itself a measure of the randomness of the output, but it bounds the fraction of detected events that cannot be attributed to the pair source, from which a CAR-dependent entropy estimate is derived in Section~\ref{sec:results}. Independently of the pair-number statistics across the Schmidt modes, under low-gain CW operation the temporal photon-pair event process is modeled as a stationary Poisson point process, for which the number of events within a fixed time interval follows a Poisson distribution and the inter-arrival times are exponentially distributed \cite{Mandel1995}. Although randomness can be extracted from photon inter-arrival times \cite{solisHowRandomAre2015b}, their exponentially distributed statistics are strongly nonuniform and generally require additional transformation, conditioning, or randomness extraction to produce uniformly distributed outputs. Direct discretization of the inter-arrival times may also introduce quantization-dependent bias. Instead of directly processing the nonuniform inter-arrival-time distribution, one can consider the probability distribution of the number of photon-pair arrivals within a fixed observation interval. For a stationary Poisson process with arrival rate $\lambda$, the probability of observing $n$ events within an interval of duration $t$ is given by:
\begin{equation}
    P\{N(t) = n\} = \frac{(\lambda t)^n}{n!} e^{-\lambda t}
    \label{eq:poisson_dist}
\end{equation}
where $N(t)$ denotes the number of arrivals within the interval $t$, and $\lambda$ is the mean event rate. Most previous time-based QRNGs have generated random numbers by evaluating photon arrival times from attenuated lasers \cite{niePracticalFastQuantum2014,yanHighspeedQuantumrandomNumber2015,aggarwalUnpredictableUniformRandom2025,banerjeeExperimentalDemonstrationHighentropy2021} or LEDs \cite{wangBiasFreeQuantumRandom2015} relative to an externally defined periodic time base.

In our implementation, random numbers are generated from the detection times of SPDC photon pairs without an external periodic timing reference or a randomness extractor. Instead of referencing the detected events to a periodic external clock, selected pair-detection events, referred to as anchor pairs, define the temporal reference for the subsequent random number generation process. Each anchor pair defines the temporal reference for a single execution of the protocol, after which a new anchor is selected from the detected pair stream. In addition, the CAR is evaluated from the same time-tag stream, so that the pair-dominated condition of the detected stream can be verified throughout generation without interrupting it and converted into an estimate of the extractable entropy.
The raw random information is extracted by evaluating the arrival time of a photon pair relative to the temporal reference defined by the anchor pair, which is distinct from the inter-arrival time between consecutive pairs. This evaluation is performed under the condition that exactly one photon-pair event is detected within the inspected interval. For an ideal detector, for which every arrival is detected, and a Poisson arrival process with rate $\lambda$, the cumulative distribution of an arrival time $t$ conditioned on exactly one arrival in the interval $[0,T]$ can be derived as
\begin{equation}
    \begin{split}
        P\{t \le \tau \mid N(T)=1\}
        &= \frac{P\{t \le \tau, N(T)=1\}}{P\{N(T)=1\}} \\
        &= \frac{P\{N(\tau)=1,\,
        N(T)-N(\tau)=0\}}{P\{N(T)=1\}} \\
        &= \frac{P\{N(\tau)=1\}
        P\{N(T)-N(\tau)=0\}}{P\{N(T)=1\}} \\
        &= \frac{\lambda \tau e^{-\lambda \tau}
        e^{-\lambda (T-\tau)}}{\lambda T e^{-\lambda T}} \\
        &= \frac{\tau}{T}, \qquad 0 \le \tau \le T .
    \end{split}
    \label{eq:unif_cdf}
\end{equation}
Here, $N(T)$ denotes the number of photon-pair arrivals in the interval of duration $T$. The corresponding probability density function is
\begin{equation}
    f_{t_{\mathrm{r}}}(\tau \mid N(T)=1) = \frac{1}{T}, \qquad 0 \le \tau \le T ,
    \label{eq:unif_pdf}
\end{equation}
which is the probability density function (PDF) of a uniform distribution. Thus, if exactly one photon-pair arrival is observed within a finite interval, its arrival time relative to the start of that interval ideally provides an unbiased random variable. The temporal reference, however, cannot be assigned directly to the arrival time of the anchor pair without accounting for detector-induced effects. Following a detection event, the SPADs remain insensitive during their dead time and may exhibit twilight events and afterpulses after the transition back to the active state \cite{stipcevicAdvancedActiveQuenching2017}. Consequently, an observation interval starting directly from an anchor-pair arrival does not provide uniform detection sensitivity over its entire duration. The distribution of relative arrival times obtained from the subsequent photon-pair arrivals is affected by detector dead time and twilight events, resulting in deviations from the ideal uniform distribution of Equation~(\ref{eq:unif_pdf}). A second limitation arises from the dead time following the photon-pair arrival within the observation interval. Although exactly one event may be detected, any subsequent event occurring within the detector dead time remains unobservable. The conditioning criterion of observing exactly one event can include intervals in which additional photon-pair arrivals occurred but were not detected, introducing a position-dependent bias near the end of the observation interval. Accounting for this dead-time-limited visibility modifies the observable arrival-time distribution from the ideal form of Equation~(\ref{eq:unif_pdf}).

To quantify this effect, consider an observation interval of duration $T$ in which exactly one photon-pair event is detected at time $\tau$. Assuming a nonparalyzable detector dead time $D$, photon-pair arrivals occurring within the interval $(\tau,\tau+D]$ are not observable. The probability of accepting an interval as containing a single detected event depends on the position of the detected event within the observation interval, resulting in a nonuniform observable arrival-time distribution. The corresponding conditional PDF of the observable relative arrival time can be expressed as
\begin{equation}
    f_{t_{\mathrm{r}}}(\tau) =
    \begin{cases} 
    \frac{\lambda e^{-\lambda (T-D)}}{
    \left[\lambda (T-D)+1\right] e^{-\lambda(T-D)} - e^{-\lambda T}}
    & \text{for } 0 \le \tau < T-D, \\
    \\
    \frac{\lambda e^{-\lambda \tau}}{
    \left[\lambda (T-D)+1\right] e^{-\lambda(T-D)} - e^{-\lambda T}}
    & \text{for } T-D \le \tau \le T .
    \end{cases}
    \label{eq:dead_pdf}
\end{equation}

The observable distribution remains uniform over the interval $0\le\tau<T-D$, whereas dead-time-limited observability of subsequent events produces a nonuniform region during the final duration $D$ of the observation interval. Consequently, conditioning on exactly one detected event is insufficient to recover the ideal uniform distribution of Equation~(\ref{eq:unif_pdf}) when detector dead time is present. 

A separate dead-time effect arises when a photon-pair event occurs shortly before the beginning of the observation interval. In this case, the detector may remain insensitive during the initial part of the interval, reducing the probability of observing events near its beginning. Even when the temporal reference is placed at a finite delay from the anchor pair, an unobserved event occurring before the observation interval can introduce a position-dependent bias in the observable arrival-time distribution. Accounting for this early dead-time-limited visibility yields the conditional PDF
\begin{equation}
    f_{t_{\mathrm{r}}}(\tau) =
    \begin{cases} 
    \frac{\lambda e^{\lambda \tau}}
    {\left[1+\lambda(T-D)\right]e^{\lambda D}-1}
    & \text{for } 0 \le \tau \le D, \\
    \\
    \frac{\lambda e^{\lambda D}}
    {\left[1+\lambda(T-D)\right]e^{\lambda D}-1}
    & \text{for } D < \tau \le T .
    \end{cases}
    \label{eq:dead_pdf_2}
\end{equation}
This distribution exhibits a nonuniform region during the initial duration $D$ of the observation interval, followed by a constant region for $D<\tau\le T$. The early- and late-dead-time effects distort opposite boundaries of the observation interval. Detailed derivations of both bias mechanisms are provided in Section~\ref{sec:bias_explanation} of the Supporting Information. As an approximate description of their combined influence, the observable arrival-time distribution may be represented by
\begin{equation}
    f_{t_{\mathrm{r}}}(\tau)=
    \begin{cases}
    \dfrac{e^{-\lambda(D-\tau)}}{T_{\mathrm{norm}}},
    & \text{for } 0\le\tau\le D, \\
    \\
    \dfrac{1}{T_{\mathrm{norm}}},
    & \text{for } D<\tau\le T-D, \\
    \\
    \dfrac{e^{-\lambda(\tau-(T-D))}}{T_{\mathrm{norm}}},
    & \text{for } T-D<\tau\le T,
    \end{cases}
    \label{eq:dead_pdf_3}
\end{equation}
where the normalization factor is given by
\begin{equation}
T_{\mathrm{norm}}=
T-2D+\frac{2(1-e^{-\lambda D})}{\lambda}.
\end{equation}

\begin{figure}[!t]
\centering
\includegraphics[width=\textwidth]{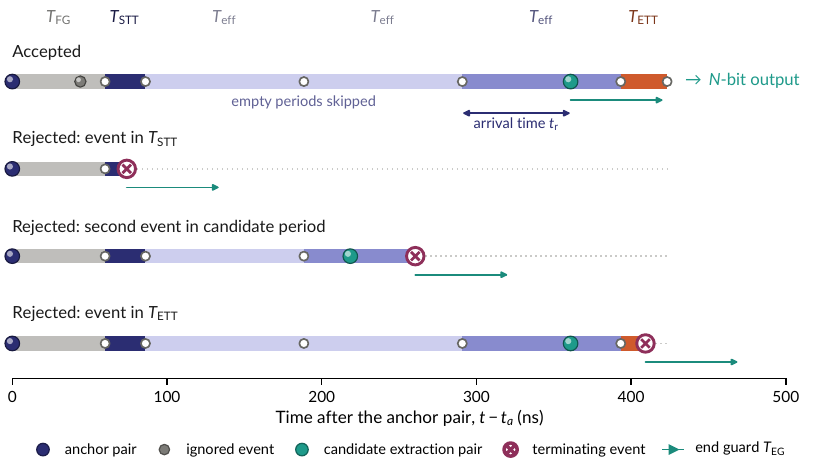}
\caption{Event-anchored arrival-time protocol, drawn to scale for the parameters used in the experiments ($T_{\mathrm{FG}}=T_{\mathrm{EG}}=60$ ns, $T_{\mathrm{STT}}=26.09$ ns, $T_{\mathrm{eff}}=102.4$ ns, $T_{\mathrm{ETT}}=30$ ns; Section~\ref{sec:results}). Each row starts at an anchor pair. Top row: an accepted attempt, in which empty effective periods are skipped, the extraction pair is the only event in its period (the candidate period) and in the following $T_{\mathrm{ETT}}$, and its relative arrival time $t_{\mathrm{r}}$ within the period is encoded. Lower rows: the three ways an attempt is rejected, by an event in $T_{\mathrm{STT}}$, a second event in the candidate period, or an event in $T_{\mathrm{ETT}}$. Events within $T_{\mathrm{FG}}$ are ignored. The end guard $T_{\mathrm{EG}}$ starts at the last event considered. The complete accept and reject logic is given as a flowchart in Figure~\ref{fig:SMarkov} of the Supporting Information.}
\label{fig:Diag}
\end{figure}

Equations~(\ref{eq:dead_pdf}) and (\ref{eq:dead_pdf_2}) hold for $T>D$ and for a stationary Poisson stream, a nonparalyzable dead time, and a period that begins at a stationary observation time. Equation~(\ref{eq:dead_pdf_3}) combines them approximately for $T>2D$, where a central interval separates the two boundary distortions; shorter periods ($T\le 2D$, or $T_{\mathrm{eff}}\le 51.2$ ns for $D=26$ ns) are treated only numerically in Section~\ref{sec:performance_modelling} of the Supporting Information. A deliberate simplification of the two-detector experiment (dead times of 23.25 and 26.75~ns; about 80\% unpaired detections) is made by modeling the pair stream as a single renewal process with one effective dead time. The model serves to identify boundary distortions and select conditioning intervals, whereas all output statistics are evaluated on the measured data. Dead times started by unpaired photons are assumed to be uncorrelated with the protocol timing, so that they lower the detected pair rate uniformly in time, an effect contained in $\lambda$. Detector-generated follow-on detections are correlated: each detector exhibits an excess immediately after its dead time (about 0.02 additional detections per preceding detection on that detector at nominal rates, increasing with count rate as expected for twilight events) and a weaker echo near twice its dead time. The rate returns to within $0.5\%$ of its stationary value by the start of the first effective period, leaving anchor-correlated variations too small to explain the residual asymmetry in Section~\ref{sec:results} (Section~\ref{sec:singles_after} of the Supporting Information). Figure~\ref{fig:Diag} illustrates the temporal conditioning introduced to approach the uniform distribution of Equation~(\ref{eq:unif_pdf}).

To suppress these detector-induced effects, the protocol introduces a sequence of conditioning intervals around the effective observation period. Immediately after the detection of an anchor pair, detector recovery and twilighting effects increase the probability of spurious photon-pair detections. To suppress these effects, a front guard interval ($T_{\mathrm{FG}}$) is
introduced after every anchor pair, during which detected photon-pair events are excluded from random-number extraction (ignored events in Figure~\ref{fig:Diag}). Although $T_{\mathrm{FG}}$ suppresses the immediate detector recovery region, the effective observation interval may still begin while a detector remains in dead time because of an unobserved photon-pair event occurring shortly beforehand. This corresponds to the early dead-time effect described by Equation~(\ref{eq:dead_pdf_2}). For this reason, a start termination trigger ($T_{\mathrm{STT}}$) is introduced immediately before the effective observation interval. If a photon-pair event is detected during $T_{\mathrm{STT}}$, the current protocol execution is terminated (second row of Figure~\ref{fig:Diag}) and the end guard described below is applied. Following $T_{\mathrm{STT}}$, consecutive effective periods of duration $T_{\mathrm{eff}}$ are examined until a candidate extraction pair is detected; empty periods are skipped (top row of Figure~\ref{fig:Diag}). To compensate for the late dead-time effect described by Equation~(\ref{eq:dead_pdf}), the observation is extended beyond the effective period by an end termination trigger ($T_{\mathrm{ETT}}$). If an additional photon-pair event is detected within this interval, the candidate extraction pair is discarded and the current protocol iteration is terminated (fourth row of Figure~\ref{fig:Diag}). When no additional photon-pair event is detected during $T_{\mathrm{ETT}}$, the candidate event is accepted as the extraction pair and its arrival time within the effective period is used for random number generation (top row of Figure~\ref{fig:Diag}). Finally, an end guard interval ($T_{\mathrm{EG}}$) is applied following the latest arrival in the observation window (end guard in Figure~\ref{fig:Diag}) before the search for the next anchor pair begins, thereby suppressing detector-recovery effects on subsequent anchor selection.

Based on the conditioning intervals described above, the random number generation procedure is carried out as follows. The arrival time of the first accepted photon pair is assigned as the anchor time and denoted by $t_a$. After the front guard interval $T_{\mathrm{FG}}$ and the start termination trigger $T_{\mathrm{STT}}$, the effective observation period begins at
\begin{equation}
    t_s = t_a + T_{\mathrm{FG}} + T_{\mathrm{STT}}.
\end{equation}
The observation interval consists of consecutive effective periods of fixed duration $T_{\mathrm{eff}}$. Each period is divided into temporal bins of width $\Delta t$, yielding $T_{\mathrm{eff}}/\Delta t$ possible time-bin positions. When a photon-pair event is detected at time $t_i$ within an effective period, its arrival time relative to the beginning of that period is given by
\begin{equation}
    t_{\mathrm{r}} = \left((t_i-t_s)\right)_{T_{\mathrm{eff}}},
\end{equation}
where $(\cdot)_{T_{\mathrm{eff}}}$ denotes the modulo operation with period $T_{\mathrm{eff}}$.
The corresponding temporal bin is obtained as
\begin{equation}
    t_{en}=\left\lfloor\frac{t_{\mathrm{r}}}{\Delta t}\right\rfloor,
\end{equation}
where $\lfloor\cdot\rfloor$ denotes the floor operation.
The candidate arrival time is accepted only if exactly one photon-pair event is detected within the corresponding effective period (the candidate period in Figure~\ref{fig:Diag}) and no additional events are detected during $T_{\mathrm {ETT}}$. Otherwise, the candidate is discarded (third and fourth rows of Figure~\ref{fig:Diag}) to preserve the conditional uniformity of the extracted random variable and to avoid introducing correlations between successive outputs. For each accepted extraction pair, the number of output bits is determined by the number of temporal bins within an effective period and is given by
\begin{equation}
    N=\left\lfloor
    \log_2\frac{T_{\mathrm{eff}}}{\Delta t}
    \right\rfloor ,
    \label{eq:bitnum}
\end{equation}
where $N$ denotes the number of encoded random bits per accepted event. For the operating points used for random-number generation,
$T_{\mathrm{eff}}/\Delta t$ is selected as an integer power of two, allowing the temporal-bin index $t_{en}$ to be mapped directly to an $N$-bit binary symbol without additional bin rejection.

\section{Experimental Section}

\begin{figure}[htbp]
\centerline{\includegraphics[width=0.46\textwidth,trim={29pt 46pt 31pt 80pt},clip]{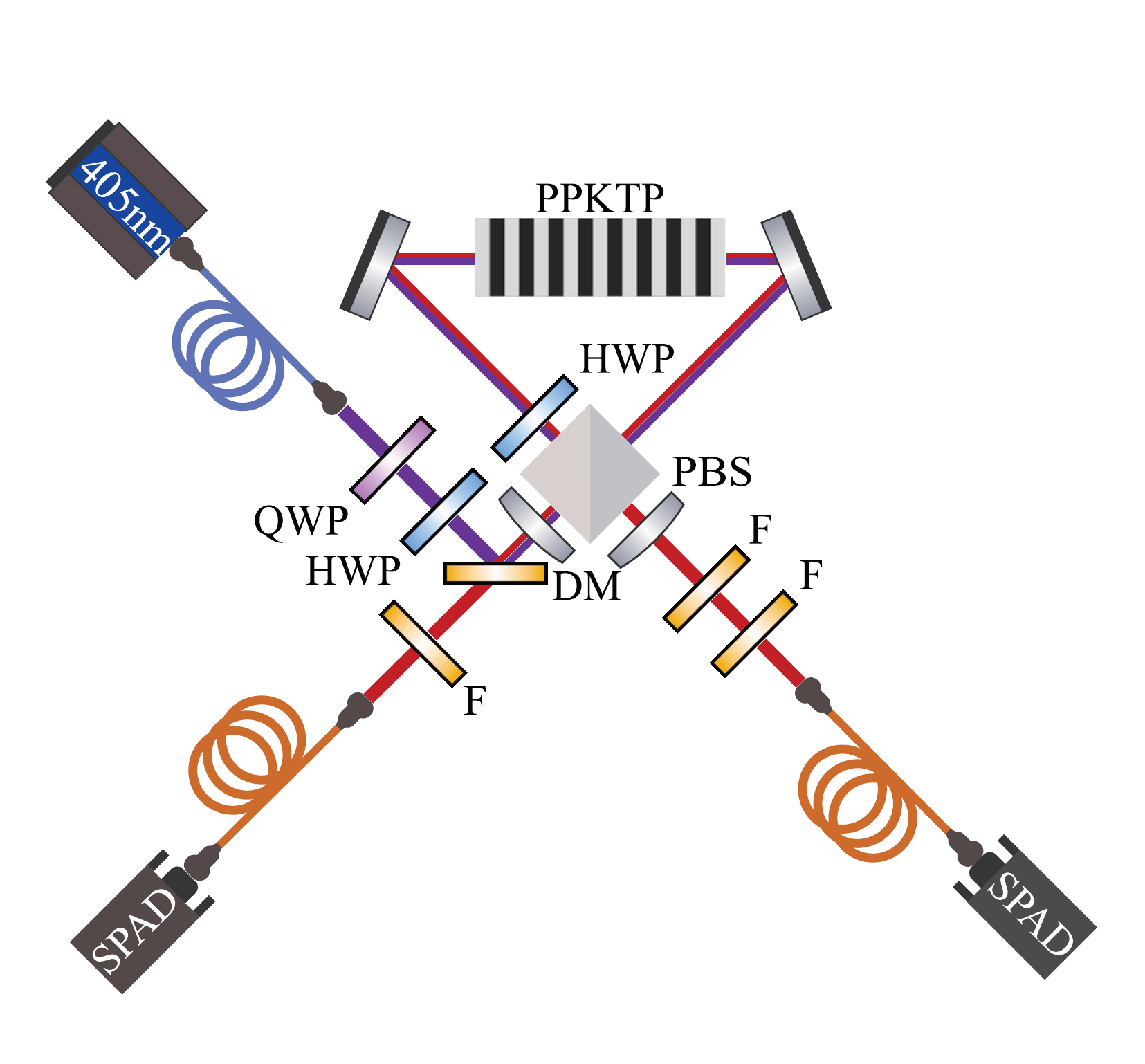}}
\caption{Experimental setup for correlated photon-pair generation and detection using a polarization Sagnac interferometer and a PPKTP crystal as the nonlinear medium for SPDC. QWP: quarter-wave plate; HWP: half-wave plate; PBS: polarizing beam splitter; PPKTP: periodically poled potassium titanyl phosphate; F: bandpass filter; DM: dichroic mirror.}
\label{fig:setup}
\end{figure}

Figure~\ref{fig:setup} shows the experimental setup used for correlated photon-pair generation and detection. Photon pairs were generated through type-II SPDC in a 30-mm-long PPKTP crystal with a poling period of 10 $\mu$m, placed in a Sagnac interferometer to enable bidirectional pumping and obtain high detected pair rates while maintaining low-pump operation to suppress multipair generation. The temperature of the PPKTP crystal was stabilized at $24~^\circ\mathrm{C}$ using a home-built temperature controller with a stability of $0.2~^\circ\mathrm{C}$. The crystal was pumped by a CW laser with a center wavelength of 405.11 nm and a full width at half maximum (FWHM) of 0.24 nm, measured using a monochromator equipped with a 2400 grooves/mm grating and a CCD camera. The pump beam was loosely focused onto the crystal using a lens with a focal length of 200 mm, while a second lens with the same focal length was placed in the counterpropagating path. The two lenses collimated the SPDC photons generated in the clockwise and counterclockwise directions. The pump power was set to approximately 700 $\mu$W, measured immediately before the QWP–HWP polarization-control stage used to adjust the polarization and phase of the pump beam. The horizontal and vertical polarization components of the pump beam were separated by a broadband antireflection-coated polarizing beam splitter (PBS) and propagated in opposite directions through the Sagnac loop, providing bidirectional pumping of the PPKTP crystal.

The orthogonally polarized photons generated through the type-II SPDC process at wavelengths near 810 nm were collected from the two output ports of the PBS. In one output path, the pump light was filtered using a dichroic mirror (DM), followed by an 810-nm bandpass filter with a 10-nm FWHM, whereas two identical bandpass filters were used in the other path. The photons were then coupled into multimode fibers with a core diameter of 100 $\mu$m and directed to two Excelitas SPCM-AQRH single-photon avalanche detector modules (SPADs), with a nominal photon detection efficiency of approximately 60\% at 810 nm, a dead time of 23--27 ns (23.25 ns and 26.75 ns measured for D1 and D2; Section~\ref{sec:setup_efficiency} of the Supporting Information), a dark-count rate below 1.5 kcps, and a timing resolution of 350 ps FWHM. The digital output signals of the detectors were converted into timestamps using a QO-TDCC8 (Quark Optical) time-tagging unit with a timing jitter of 20 ps or less and a digital resolution of 100 ps, so that all timestamps lie on a 100-ps grid. Correlated photon-pair events were identified from the relative detection times of the two detector channels, D1 and D2, after a 1.1-ns delay compensation of D1 (0.9--1.0 ns at 1.5 mW; Section~\ref{sec:car_pump} of the Supporting Information), using the criterion
\(|t_{\mathrm{D1}}-t_{\mathrm{D2}}|\leq1.1\) ns evaluated inclusively on the 100-ps grid, which corresponds to 23 delay values and an effective coincidence window of 2.3 ns. The time of a photon pair was taken as the midpoint of its two timestamps, which places pair times on a 50-ps grid. The resulting timestamps were used both as the experimental input to the QRNG method and for the CAR analysis.

\section{Results and Discussion}\label{sec:results}

The performance of the QRNG is governed primarily by the rate and stability of the detected photon-pair stream. Six separate 10-min acquisitions (runs 1 to 6), recorded on the same day under the same nominal conditions, form the 1-h data set. The single-count rates were $4.518\pm0.211$ Mcps for D1 and $3.685\pm0.161$ Mcps for D2, and the directly measured coincidence rate was $0.853\pm0.038$ Mcps (mean $\pm$ standard deviation over the six runs, here and below). The Klyshko efficiency \cite{signoriniOnchipHeraldedSingle2020} was evaluated from the raw coincidence rate $C$ as $2C/(S_{\mathrm{D1}}+S_{\mathrm{D2}})$, the harmonic mean of the per-arm values $C/S_{\mathrm{D1}}$ and $C/S_{\mathrm{D2}}$, and averaged $20.8\%$ (standard deviation $0.55\%$; $19.9\%$ with accidental subtraction). The CAR was evaluated as the ratio of accidental-subtracted to accidental coincidences within the coincidence window, with the accidental level taken as the mean coincidence count after shifting one channel by $\pm0.5$, $\pm1.0$, $\pm1.5$, and $\pm2.0~\mu$s, far outside the correlation peak (Section~\ref{sec:setup_efficiency} of the Supporting Information). The resulting CAR was $21.3\pm1.3$. For a nonparalyzable detection system, the inter-coincidence time is approximated by the delayed-exponential model $T_{\mathrm{inter}}=D+X$, where $X$ is exponentially distributed with rate $\lambda$; the mean inter-coincidence time then gives the dead-time-corrected coincidence rate
\begin{equation}
    \lambda =
    \frac{1}{\langle T_{\mathrm{inter}}\rangle-D},
    \label{eq:coinc_rate}
\end{equation}
where $\langle T_{\mathrm{inter}}\rangle$ is the measured mean time between consecutive coincidence events and $D=26$ ns is the effective detector dead time adopted in the analysis.

Using this relation, the average dead-time-corrected coincidence-rate parameter was estimated to be $0.872$ Mcps, with a standard deviation of $0.040$ Mcps across the six runs, exceeding the directly measured coincidence rate of $0.853$ Mcps as expected for dead-time losses. This quantity is distinguished from the directly measured coincidence rate and from the loss-corrected pair-rate estimate introduced below. The Klyshko efficiency, CAR, and corrected coincidence-rate parameter varied by about $6\%$ or less (relative standard deviation) across the six runs. A CAR of about 21 means that roughly one in 22 detected coincidences is accidental; the detected stream therefore remained dominated by correlated photon pairs, and the pair generation and collection conditions were similar in all six runs.

For a temporal bin width of $\Delta t=100$ ps, the minimum effective-period duration required to encode $N$ bits per extraction pair follows from Equation~(\ref{eq:bitnum}) and is given by
\begin{equation}
    T_{\mathrm{eff,min}} = 2^N \Delta t,
    \label{eq:min_teff}
\end{equation}
which, for the temporal bin width used in the analysis, becomes $T_{\mathrm{eff,min}}=2^N\times100$ ps. The bin width $\Delta t=100$ ps is the digital resolution of the time tagger and lies well below the 350-ps timing jitter of the detectors.

The effective-period duration $T_{\mathrm{eff}}$ determines both the probability of accepting a photon-pair event and the number of bits generated from each accepted extraction pair. Shorter effective periods reduce the probability of multiple photon-pair arrivals within the same period and thus increase the fraction of periods satisfying the single-event condition. Increasing $T_{\mathrm{eff}}$, however, allows a larger number of temporal bins to be resolved and consequently increases the number of bits encoded per accepted extraction pair. The selection of $T_{\mathrm{eff}}$ therefore involves a trade-off between the extraction-pair rate and the number of bits generated per accepted event. The resulting extraction-pair rate is additionally determined by the frequency at which effective periods are evaluated, the time allocated to the conditioning intervals, and the overall protocol success probability.

Considering these competing effects, the dependence of the bit generation rate on $T_{\mathrm{eff}}$ was evaluated on the 1-h data set and the 3.2-mW acquisition with $T_{\mathrm{FG}}=60$ ns, $T_{\mathrm{STT}}=26.09$ ns, and $T_{\mathrm{ETT}}=30$ ns (Section~\ref{sec:performance_modelling} of the Supporting Information). In the renewal model, a termination trigger removes its boundary distortion when it is at least as long as the dead time; $T_{\mathrm{STT}}$ was therefore set close to the effective dead time $D=26$ ns and $T_{\mathrm{ETT}}$ above the longer measured channel dead time (26.75 ns). At the nominal pump power, the average rate was 3.185 Mbps at 25.6 ns and nearly flat between 51.2 and 409.6 ns (3.537 to 3.926 Mbps, maximum at 204.8 ns), whereas at 3.2 mW it peaked at 8.281 Mbps for 102.4 ns (Table~\ref{tab:teff_scan} of the Supporting Information). $T_{\mathrm{eff}}=102.4$ ns (1024 temporal bins, 10 bits per accepted extraction pair) was therefore adopted as the common operating point for all measurements; it gives $3.809$ Mbps on average over the 1-h data set, about 3\% below the nominal-power maximum.

To experimentally evaluate the effects of detector-induced bias and the conditioning intervals introduced in the protocol, the full 1-h data set was processed using four different protocol configurations with the same effective period ($T_{\mathrm{eff}}=102.4$ ns), bin width, and 10-bit encoding. Using the same input data allows the resulting output statistics to be compared without introducing differences arising from temporal variations in the photon-pair source. In all configurations, the end guard interval was set equal to the corresponding front guard interval, $T_{\mathrm{EG}}=T_{\mathrm{FG}}$. The configurations consisted of short guard intervals ($T_{\mathrm{FG}}=T_{\mathrm{EG}}=26$ ns), longer guard intervals ($T_{\mathrm{FG}}=T_{\mathrm{EG}}=60$ ns), the longer guard intervals combined with the end termination trigger ($T_{\mathrm{ETT}}=30$ ns), and the complete protocol including the longer guard intervals, $T_{\mathrm{ETT}}$, and the start termination trigger ($T_{\mathrm{STT}}=26.09$ ns). The generated outputs were compared in terms of the average absolute bit bias, average empirical bias-derived min-entropy, the sum of squared bit-bias $z$ values over the ten bit positions ($\chi^2_{10}$, 10 degrees of freedom), and output bit generation rate, as summarized in Table~\ref{tab:conditioning_results}.
For each bit position $j$, an empirical bias-derived min-entropy estimate was calculated as

\begin{equation}
    \widehat H_{\min,j}
    =
    -\log_2
    \left[
    \max\left(p_j(1),1-p_j(1)\right)
    \right].
\end{equation}

The reported value $\widehat H_{\min,\mathrm{avg}}$ is an average empirical bias-derived min-entropy estimate over the encoded bit positions and does not represent a composable quantum min-entropy bound.

\begin{table}[htbp]
\centering
\setlength{\tabcolsep}{5pt}
\caption{Statistical properties and bit generation rates obtained from the same 1-h data set using different conditioning configurations ($1.37$--$1.48\times10^{9}$ words each). The end guard interval was set equal to the front guard interval in all configurations. $\chi^2_{10}$ is the sum of the squared bit-bias $z$ values over the ten bit positions; the $1\%$ critical value for 10 degrees of freedom is 23.2.}
\label{tab:conditioning_results}
\begin{tabular}{lcccc}
\toprule
Configuration &
\makecell{Avg. Abs.\\Bit Bias} &
$\widehat H_{\min,\mathrm{avg}}$ &
$\chi^2_{10}$ &
\makecell{Bit Rate\\(Mbps)} \\
\midrule

$T_{\mathrm{FG}}=T_{\mathrm{EG}}=26$ ns
& $6.142 \times 10^{-4}$ & $0.99823$ & $53808$ & $4.101$ \\

$T_{\mathrm{FG}}=T_{\mathrm{EG}}=60$ ns
& $3.064 \times 10^{-4}$ & $0.99912$ & $14813$ & $4.016$ \\

Guards+$T_{\mathrm{ETT}}$
& $0.878 \times 10^{-4}$ & $0.99975$ & $756$ & $3.894$ \\

Full protocol
& $0.201 \times 10^{-4}$ & $0.99994$ & $36.0$ & $3.809$ \\
\bottomrule
\end{tabular}
\end{table}

As shown in Table~\ref{tab:conditioning_results}, increasing the duration of the guard intervals and progressively introducing the termination-trigger intervals reduce the average absolute bit bias and increase the average bias-derived entropy toward unity. The average absolute bit bias decreases from $6.142\times10^{-4}$ for $T_{\mathrm{FG}}=T_{\mathrm{EG}}=26$ ns to $0.201 \times 10^{-4}$ for the complete protocol, while $\widehat H_{\min,\mathrm{avg}}$ increases from $0.99823$ to $0.99994$. Each successive step is statistically resolved: paired block-bootstrap comparisons over 1-s blocks of the same coincidence stream give $95\%$ confidence intervals for the change in average absolute bit bias of $[-3.18,-2.96]$, $[-2.32,-2.07]$, and $[-0.76,-0.55]\times10^{-4}$ for the three successive additions, and adding $T_{\mathrm{STT}}$ alone reduces $\chi^2_{10}$ from 756 to 36. These improvements are accompanied by a reduction in the output bit generation rate from $4.101$ Mbps to $3.809$ Mbps, corresponding to a decrease of approximately $7.1\%$. The results reflect the expected trade-off between suppression of detector-induced bias and output bit generation rate.

\begin{figure}[htbp]
    \centerline{\includegraphics[width=0.48\textwidth]{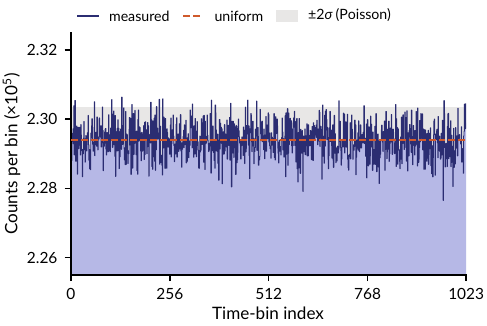}}
    \caption{Distribution of the random numbers generated from one 10-min run using the complete conditioning protocol with $T_{\mathrm{eff}}=102.4$ ns. The dashed line marks the uniform expectation and the gray band $\pm2$ standard deviations of a Poisson count.}
    \label{fig:rng_dist}
\end{figure}

To examine the distribution of the generated random numbers, the complete protocol was applied to one 10-min run of the same data set using $T_{\mathrm{eff}}=102.4$ ns and the conditioning parameters given above. The resulting random numbers, ranging from 0 to 1023, are shown in Figure~\ref{fig:rng_dist} (see Section~\ref{sec:incomplete_distributions} of the Supporting Information for the random number distributions obtained with incomplete conditioning configurations).

The generated random numbers are distributed across all 1024 temporal-bin values without an apparent systematic dependence on the bin index. The remaining statistical deviations from an ideal uniform distribution are further evaluated through the bitwise bias, bias-derived entropy, and statistical test results presented below.

\begin{figure}[htbp]
    \centerline{\includegraphics[width=\columnwidth]{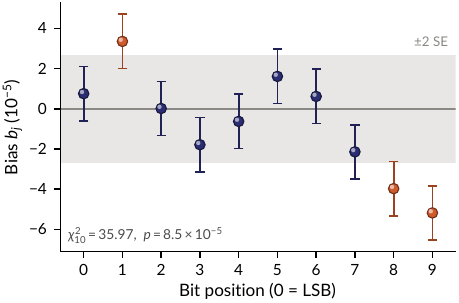}}
    \caption{Bias of the individual bit positions evaluated from the random numbers generated from the 1-h data set. Error bars are one standard error ($1.35\times10^{-5}$); the gray band marks $\pm2$ standard errors, and positions with $|z|>2$ are shown in orange.}
    \label{fig:bias}
\end{figure}

The complete protocol was subsequently applied to the full 1-h data set to evaluate the statistical properties of the generated output on a larger sample. The generation process produced approximately 1.714 GB of raw random data. Since each accepted extraction pair generates a 10-bit random number, the bias of each bit position was evaluated separately as
\begin{equation}
    b_j=p_j(1)-0.5\,
\end{equation}
where $p_j(1)$ denotes the probability of observing a value of 1 at bit position $j$. The resulting bitwise biases are shown in Figure~\ref{fig:bias}.
    
As shown in Figure~\ref{fig:bias}, the measured biases remain below $6\times10^{-5}$ in magnitude for all 10 bit positions, with a standard error of $1.35\times10^{-5}$ for each position over the $1.371\times10^{9}$ generated words. The two most significant bits carry small negative biases, $z=-3.84$ for bit 9 and $z=-2.94$ for bit 8, and the sum of squared $z$ values over the ten positions, $\chi^2=35.97$ with 10 degrees of freedom ($p=8.5\times10^{-5}$), shows that this pattern is statistically resolved. The bit-9 bias is negative in all six runs. In the 1024-bin arrival-time histogram it corresponds to a deficit of $0.027\%$ of events in the last quarter of the effective period (bins 768--1023, $-5.7$ standard errors) and an excess of $0.010\%$ in the first quarter (bins 0--255, $+2.1$ standard errors). The origin of this residual asymmetry is not isolated by the present data; at $T_{\mathrm{eff}}=25.6$ ns it has the opposite sign (Table~\ref{tab:teff25} of the Supporting Information). The full 1024-bin histogram remains consistent with a uniform distribution ($\chi^2=1088.8$, 1023 degrees of freedom, $p=0.075$).

To further evaluate the statistical properties of the generated output, the random data obtained from the 1-h data set were analyzed using the Dieharder test suite (v3.31.1) and the NIST SP 800-22 test suite (STS 2.1.2). Dieharder \cite{brown2013dieharder} applies a collection of statistical tests designed to detect different forms of nonrandom behavior, including deviations in bit distributions and correlations within the tested sequences \cite{RandomnessTestingRandom2022}. The outputs of the six runs were concatenated in acquisition order into a single binary file of $1.371\times10^{10}$ bits, and the full default battery (\texttt{dieharder -a}) was applied to it. Several tests in the battery consume more data than the file contains, so Dieharder rewound the file 143 times over the complete run; the reported results thus include reuse of the same finite sequence, which tends to reinforce, rather than conceal, any systematic pattern in the data.

\begin{figure}[!t]
    \centering
    \includegraphics[width=\textwidth]{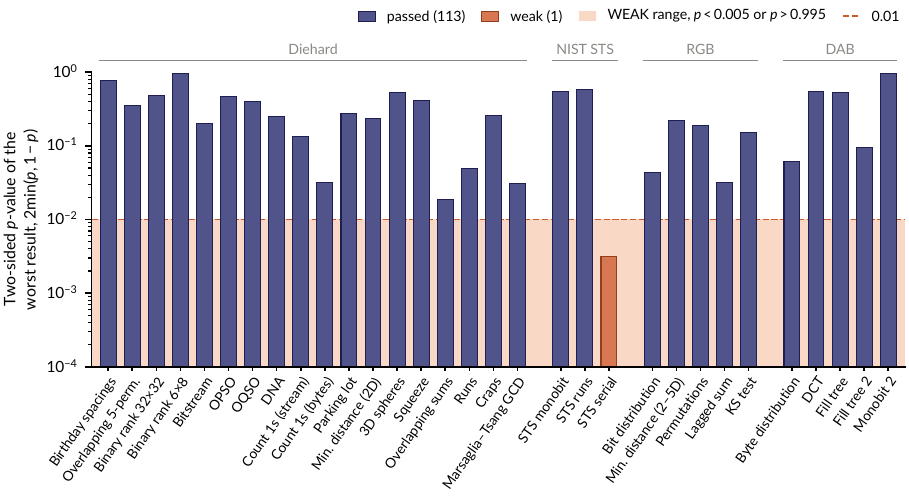}
    \caption{Dieharder results for the raw output of the 1-h data set ($1.371\times10^{10}$ bits; full default battery), one bar per test. Dieharder flags a result as \texttt{WEAK} when $p<0.005$ or $p>0.995$, so each bar shows the two-sided value $2\min(p,1-p)$ of the result of that test farthest from $p=0.5$; tests with several results are represented by their worst one. Bars inside the shaded region fall in the \texttt{WEAK} range. Of the 114 results, 113 passed and one, \texttt{sts\_serial} with 13-bit tuples ($p=0.998$), is \texttt{WEAK}.}
    \label{fig:Fig6}
\end{figure}

Unlike many QRNG implementations in which randomness extraction is applied before statistical testing \cite{niePracticalFastQuantum2014,waynePhotonArrivalTime2009}, the generated data were evaluated directly without applying a randomness extractor. The Dieharder test results are shown in Figure~\ref{fig:Fig6}.

Of the 114 Dieharder test results, 113 were classified as \texttt{PASSED} and one as \texttt{WEAK} (\texttt{sts\_serial} with 13-bit tuples, $p=0.998$, near the upper boundary of the acceptance interval). Extreme $p$-values near either 0 or 1 are expected for an ideal source, whose $p$-values are uniformly distributed: about 1\% of the results of a battery, i.e., about one of the 114, fall in the \texttt{WEAK} range ($p<0.005$ or $p>0.995$), and Dieharder treats such a result as inconclusive rather than as a failure. The outputs of the incomplete conditioning configurations of Table~\ref{tab:conditioning_results} (short guard, long guard, and long guard with $T_{\mathrm{ETT}}$) pass 60, 70, and 96 of the 114 results, with their failures concentrated in the monobit, serial, bit-distribution, lagged-sum, and byte-distribution tests, which respond directly to bit bias (Figure~\ref{fig:dieharder_conf} of the Supporting Information). For the NIST SP 800-22 suite, 100 sequences of $10^6$ bits taken from the start of the same file were tested at $\alpha=0.01$. Of the 188 test statistics, 187 passed both the proportion and the $p$-value uniformity criteria; the remaining one, a non-overlapping template test, reached a proportion of 95/100 with uniformity $p=0.96$, which is within the statistical fluctuation expected when 148 template statistics are evaluated at $\alpha=0.01$ (Section~\ref{sec:Testsuites} of the Supporting Information). Together with the bitwise bias and the min-entropy estimates below, these results indicate that the protocol produces random sequences with low measured bias without a randomness extractor, apart from the small residual bias of the most significant bit reported above.

The statistical tests detect structure but do not bound the unpredictability of the output. For this purpose, the 1-h output was treated as samples from a trusted device whose 10-bit words are independent and identically distributed, and the min-entropy per word was estimated from the frequency of the most common word value. The most frequent of the 1024 values gives $\widehat{H}_{\min}=9.9956$ bits per word; the one-sided $99\%$ Clopper--Pearson upper bound on its probability gives $H_{\min}\geq9.9927$ bits per word, and $H_{\min}\geq9.9902$ bits per word after a Bonferroni correction over all 1024 values. The independence assumption is supported by the absence of significant serial correlation: the lag-1 correlation coefficient of the words is $6.0\times10^{-5}$ (standard error $2.7\times10^{-5}$), and the largest of 110 lag correlations evaluated for lags 1 to 10, for the words and for each bit position, is 2.65 standard errors. As an additional, model-free reference, the NIST SP 800-90B non-IID estimators were applied to $10^6$-bit segments of the serialized output and returned 0.83--0.88 bits per bit, limited in almost all cases by the compression estimator. This range matches the $0.8535\pm0.0287$ bits per bit that the same estimator returns for full-entropy binary sequences of the same length \cite{aslanObservationsNISTSP2025}, and therefore reflects the finite-sample behavior of the estimator rather than a deficit of the source. These bounds assume trusted devices; certifying the output against an adversary who knows or controls the source or detectors would require additional measurements, such as entropic uncertainty relations with conjugate measurements \cite{xuExperimentalFastQuantum2016,caoSourceIndependentQuantumRandom2016}.

The CAR links the condition of the photon-pair source to these entropy bounds. A fraction $f_{\mathrm{acc}}=1/(1+\mathrm{CAR})$ of the detected coincidences are accidental coincidences between uncorrelated detections rather than single SPDC pair emissions. The corresponding normalized cross-correlation, $g^{(2)}_{\mathrm{si}}(0)\approx\mathrm{CAR}+1\approx22$, exceeds the Cauchy--Schwarz bound of 2 for classical fields whose individual arms are at most thermal \cite{clauserExperimentalDistinctionQuantum1974,kuzmichGenerationNonclassicalPhoton2003}, ruling out such classical light. Within the trusted-device model, we consider an adversary who knows the detection times of all accidental coincidences and their protocol roles (anchor or extraction pair, which in practice depend on genuine pairs). The genuine pairs are treated as the trusted entropy source characterized above, and each coincidence is taken to be accidental independently with probability $f_{\mathrm{acc}}$. Because each word encodes the extraction-pair arrival time relative to the anchor pair, a single accidental pair leaves the word determined by the unknown genuine pair, whereas accidental events within $T_{\mathrm{STT}}$ or $T_{\mathrm{ETT}}$ only terminate an attempt. To leading order in $f_{\mathrm{acc}}$, a word is therefore known to the adversary only when both pairs are accidental, with probability $f_{\mathrm{w}}=f_{\mathrm{acc}}^2$.

For the extractor-free raw output, the single-word guessing probability satisfies $p_{\mathrm{guess}}\leq(1-f_{\mathrm{w}})\,2^{-H_{\min}}+f_{\mathrm{w}}$, giving a single-word min-entropy of 8.38 bits at the nominal CAR (about one known word in 500). Against this adversary, raw words do not carry 9.99 bits each; the trusted-device bound holds only when the accidental coincidences are not known to an observer. When long blocks are processed by a seeded randomness extractor \cite{tomamichelLeftoverHashingQuantum2011,maQuantumRandomNumber2016}, known words contribute no entropy and remaining words contribute $H_{\min}$ each, giving an estimated extractable min-entropy per word of
\begin{equation}
    h = (1-f_{\mathrm{w}})\,H_{\min},
    \label{eq:car_entropy}
\end{equation}
where $H_{\min}=9.9902$ bits per word is the trusted-device bound. Equation~(\ref{eq:car_entropy}) is a model-based estimate rather than a security proof, and because no extractor was implemented, all extractable rates below are model estimates. Configurations in which a second accidental coincidence limits the possible time of an unknown pair also occur at order $f_{\mathrm{acc}}^2$ and reveal part of a word. They are neglected in $f_{\mathrm{w}}=f_{\mathrm{acc}}^2$, and doubling $f_{\mathrm{w}}$ is used as an allowance for them (Section~\ref{sec:car_entropy} of the Supporting Information, which also gives the $\approx10^{-4}$ bits per word finite-size correction for the 1-h data set). At the nominal CAR of 21.3 ($f_{\mathrm{acc}}=0.045$, $f_{\mathrm{w}}=0.0020$), $h=9.97$ bits per word (9.95 with the doubled $f_{\mathrm{w}}$), corresponding to 3.79 Mbps of extractable output from the 3.809 Mbps raw output. Across the six runs, $h$ spans 9.966--9.973 bits per word, and to leading order it exceeds 9.9 bits per word for any $\mathrm{CAR}\geq10$. Attributing all accidental coincidences to the adversary is conservative because most arise from unpaired SPDC photons and are themselves random. The estimate does not cover device control or light injected at the pair inter-detector delay, which require source-independent methods \cite{caoSourceIndependentQuantumRandom2016,xuExperimentalFastQuantum2016}; light injected at other delays forms no coincidences directly but raises the accidental coincidence rate and the dead-time losses, lowering the CAR. For coincidence half-widths of 0.2--1.5 ns, $h$ varies by less than 0.04 bits per word at nominal power and by 0.27 bits per word at 3.2 mW (Table~\ref{tab:car_window} of the Supporting Information).
In 360 10-s windows across the six runs, the CAR was $21.3\pm1.5$ (mean $\pm$ standard deviation; range 17.6--24.4, lowest in runs 3 and 4; Figure~\ref{fig:car_timeseries} of the Supporting Information). With a counting uncertainty of $\approx0.07\%$ per window, this spread reflects source and detection variations within and between runs. Throughout, $h$ remains at 9.96 bits per word or above (9.93 with the doubled $f_{\mathrm{w}}$). A CAR evaluated in such short windows from the same time tags can serve as an in-line alarm for reduced source quality during generation.

To test a wider CAR range, acquisitions with the same setup at 1.5 mW (seven acquisitions) and 3.2 mW were analyzed alongside the 0.70-mW data (Section~\ref{sec:car_pump} of the Supporting Information). The CAR decreased to $9.9\pm0.4$ at 1.5 mW, matching the inverse-power scaling expected when the accidental coincidences grow with the product of the single-count rates (9.8 predicted from the nominal value), and to 6.35 at 3.2 mW. In every acquisition, the shifted-channel accidental rate matched the product of the single-count rates and coincidence window within $0.5\%$. On equal $1.3\times10^{6}$-word samples, the average absolute bit bias, 1024-bin $\chi^2$ test, and word-level min-entropy bound showed no statistically significant CAR dependence. At 0.70, 1.5, and 3.2 mW, $h$ from Equation~(\ref{eq:car_entropy}) was 9.97, 9.90, and 9.71 bits per word (9.95, 9.82, and 9.53 with the doubled $f_{\mathrm{w}}$), whereas the single-word value fell from 8.38 to 6.73 and 5.67 bits per word. The 3.2-mW values use the 15-s trusted-device bound ($h=9.80$ bits per word with the 1-h bound). The CAR thus quantifies the fraction of coincidences that cannot be attributed to the photon-pair source rather than a degradation of the measured output statistics. Over this range, the associated cost remains below 0.5 bits per word in extractable entropy, whereas single raw words lose 1.6 to 4.2 bits.

To investigate the scalability of the QRNG, the pump power was increased from the nominal value of approximately 700 $\mu$W to 3.2 mW. Under these conditions, the dead-time-corrected coincidence-rate parameter increased to approximately $\lambda=2.422$ Mcps, while the CAR, evaluated with the same definition as above, decreased to 6.35 because the accidental coincidence rate grows with the product of the single-count rates (0.31 Mcps at this power). The resulting random-number generation performance obtained from a 15-s acquisition is summarized in Table~\ref{tab:pump_results}.

\begin{table}[htbp]
\centering
\caption{Random-number generation performance obtained at a pump power of 3.2 mW.}
\label{tab:pump_results}
\begin{tabular}{ccc}
\toprule
Avg. Abs. Bit Bias &  $\widehat H_{\min,\mathrm{avg}}$ & Bit rate (Mbps) \\
\midrule
% >>>>>>>>>>>>>>>>>>>>>>>>>>>>>>>>>>>>>>>>>>>>>>>>>>>>>>>>>>>>
% Table data
% >>>>>>>>>>>>>>>>>>>>>>>>>>>>>>>>>>>>>>>>>>>>>>>>>>>>>>>>>>>>
 $0.905 \times 10^{-4}$ & $0.99974$ & $8.281$  \\

\bottomrule
\end{tabular}
\end{table}

At 3.2 mW, the higher coincidence rate approximately doubled the raw rate to $8.281$ Mbps, with low average absolute bit bias and average bias-derived entropy close to unity (Table~\ref{tab:pump_results}). However, the increased count rates exceeded the acquisition buffer capacity and prevented continuous operation. The method used at nominal power gives a trusted-device bound of $H_{\min}\geq9.9006$ bits per word after Bonferroni correction. For a CAR of 6.35 ($f_{\mathrm{acc}}=0.136$, $f_{\mathrm{w}}=0.018$), Equation~(\ref{eq:car_entropy}) gives $h=9.71$ bits per word, corresponding to an estimated 8.04 Mbps after seeded extraction. The block estimate decreases only slightly, whereas the higher guessing probability reduces the single-word min-entropy to 5.67 bits per word.

Although the demonstrated bit generation rate under increased pump power was limited by the acquisition hardware, the performance of the protocol is determined by the interplay between the coincidence rate, the effective-period duration, and the conditioning intervals. To investigate these limits independently of the experimental hardware, an
event-driven Monte Carlo simulator based on the renewal-process model was developed (see Section~\ref{sec:performance_modelling} of the Supporting Information). The simulator reproduces the full protocol state machine to estimate the extraction-pair rate as a function of the conditioning parameters, effective-period duration, and coincidence-rate parameter. The resulting extraction-pair rate was then converted into the corresponding random bit generation rate using Equation~(\ref{eq:bitnum}).

\begin{figure}[htbp]
        \centerline{\includegraphics[width= 0.48\textwidth]{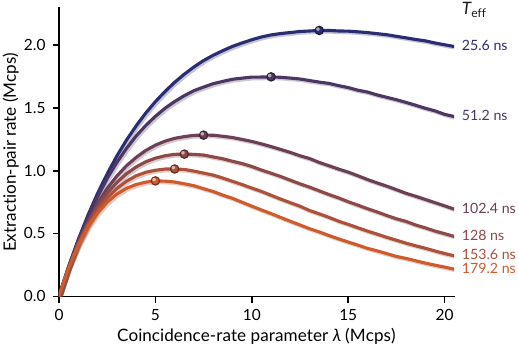}}
            \caption{Monte Carlo simulated extraction-pair rate as a function of the coincidence-rate parameter $\lambda$ for different effective-period durations $T_{\mathrm{eff}}$. Points mark the maximum of each curve.}
        \label{fig:9_slices}
    \end{figure}

Figure~\ref{fig:9_slices} shows the simulated extraction-pair rate as a function of the coincidence-rate parameter $\lambda$ for several
effective-period durations. The conditioning parameters were fixed to the experimentally adopted values while $T_{\mathrm{eff}}$ was varied between 25.6 ns and 179.2 ns.

As shown in Figure~\ref{fig:9_slices}, increasing the coincidence-rate
parameter $\lambda$ does not necessarily increase the extraction-pair rate. At higher coincidence rates, the probability of observing multiple photon-pair events within the same effective period increases, causing more protocol iterations to be rejected. Consequently, for each effective-period duration there exists an optimum coincidence rate that maximizes the extraction-pair rate and, for that fixed $T_{\mathrm{eff}}$, the corresponding random bit generation rate. Likewise, increasing the effective-period duration increases the number of encoded bits per accepted event but simultaneously reduces the protocol success probability. The optimum operating point is determined by the combined trade-off between these competing effects.

To estimate the performance achievable from the same photon-pair source in the absence of the estimated optical transmission and detector-efficiency losses, the measured rates were corrected using the loss and detector-response model described in Sections~\ref{sec:setup_efficiency} and \ref{sec:rate_projection} of the Supporting Information. The resulting pair-rate estimate was then used as the input to the event-driven Monte Carlo model, while retaining the experimentally adopted detector dead time of 26 ns, to determine the corresponding extraction-pair and random bit generation rates. The correction uses the first 60 s of run 5 of the 1-h data set, with channel dead times of 26.75 ns and 23.25 ns obtained from the onset of the measured inter-arrival histograms, and each projection is the mean of 15 independent simulation runs.

The resulting comparison between the experimentally observed performance and the loss-corrected performance projection is summarized in Table~\ref{tab:ideal_vs_exp}.

\begin{table}[htbp]
\centering
\setlength{\tabcolsep}{4pt}

\caption{Comparison of the experimentally demonstrated performance under the nominal operating conditions and the Monte Carlo projection after correction for the estimated optical-transmission and detector-efficiency losses. The experimentally adopted detector dead time of 26 ns is retained in the loss-corrected projection.}
\label{tab:ideal_vs_exp}
\begin{tabular}{lccccc}
\toprule
Case &
\makecell{Rate\\Parameter} &
\makecell{Rate\\(Mcps)} &
\makecell{$T_{\mathrm{eff}}$\\(ns)} &
\makecell{Bits per\\Event} &
\makecell{Bit Rate\\(Mbps)} \\
\midrule

Experimental
& $\lambda$
& $0.872$
& $102.4$
& $10$
& $3.809$ \\

Loss-corrected
& $R_{\mathrm{pair}}$
& $7.82$
& $25.6$
& $8$
& $15.24$ \\

\bottomrule
\end{tabular}
\end{table}

In Table~\ref{tab:ideal_vs_exp}, the measured dead-time-corrected coincidence-rate parameter $\lambda=0.872$ Mcps gives an average rate of $3.809$ Mbps at $T_{\mathrm{eff}}=102.4$ ns (10 bits per accepted extraction pair). The nominal per-channel efficiency $\eta=0.372$, estimated from optical transmission and detector efficiency, yields an inferred source pair rate of $7.82$ Mcps and a substantial fraction of unpaired single counts. These unheralded detections are expected from spectral and spatial partner loss (broadband pump and 100-$\mu$m multimode fibers) and pump-induced light, whereas dark counts ($<1.5$ kcps per channel) are negligible (Section~\ref{sec:setup_efficiency} of the Supporting Information). With $7.82$ Mcps as the pre-dead-time input, the event-driven Monte Carlo model projects a maximum rate of $15.24$ Mbps (standard deviation of $0.01$ Mbps over 15 simulation runs; accuracy is set by the model assumptions). Attributing all unpaired counts instead to lower heralding efficiencies gives $20.85$ Mcps and $16.16$ Mbps, bracketing the projection between about 15 and 16 Mbps (Section~\ref{sec:rate_projection} of the Supporting Information; Table~\ref{tab:ideal_vs_exp} reports the nominal-efficiency case). This conditional projection assumes unit detection efficiency, a single 26-ns dead time, and no unpaired detections, accidental coincidences, twilight events, or afterpulses, indicating the gain available from higher collection and detection efficiency rather than a demonstrated rate.

For the loss-corrected detection conditions, the maximum random bit
generation rate among the evaluated operating points is obtained at
$T_{\mathrm{eff}}=25.6$ ns, corresponding to 8 bits per accepted
extraction pair. The extraction-pair rate increases as
$T_{\mathrm{eff}}$ is reduced over the operating points considered,
demonstrating that the operating point maximizing the random bit generation
rate does not coincide with the highest extraction-pair rate. The same loss-correction procedure was also applied to the 3.2-mW
high-pump-power measurement. In this case, the inferred source-side pair rate increased to $R_{\mathrm{pair}}=27.22$ Mcps. Using this rate as the pre-dead-time input to the same event-driven Monte Carlo model yields a maximum projected random bit generation rate of $14.97\pm0.02$ Mbps at $T_{\mathrm{eff}}=12.8$ ns, corresponding to 7 bits per accepted extraction pair. Further details of the high-power loss correction and optimization are provided in Section~\ref{sec:rate_projection} of the Supporting Information.

The statistical quality of the output is preserved at $T_{\mathrm{eff}}=25.6$ ns. With 8-bit words, the 1-h data set gave an average absolute bit bias of $0.19\times10^{-4}$, a uniform 256-bin distribution ($\chi^2$ test, $p=0.12$), and $H_{\min}\geq7.995$ bits per word, at an output rate of 3.185 Mbps, within $0.3\%$ of the simulated 3.192 Mbps (Table~\ref{tab:teff25} of the Supporting Information).

The comparison indicates that photon-pair collection and detection
efficiency constitute major limitations to the experimentally demonstrated QRNG rate under the nominal operating conditions. However, for the two loss-corrected source rates evaluated here, increasing the inferred pair rate from $7.82$ Mcps to $27.22$ Mcps changes the optimized bit rate only from $15.24$ Mbps to $14.97$ Mbps. This behavior indicates a strong dead-time limitation in this regime, while not excluding a higher optimum at an intermediate source rate. Acquisition-hardware throughput constitutes an additional practical limitation at the experimentally investigated high count rates.

Earlier arrival-time QRNGs using a periodic reference and attenuated laser or LED light reach higher rates, limited mainly by the detector (Table~\ref{tab:comparison}). Digitizing the interval between successive photons \cite{waynePhotonArrivalTime2009,wahlUltrafastQuantumRandom2011} requires no periodic reference but gives exponentially distributed raw values. In the present scheme, a detected photon pair in the coincidence stream defines the reference for a later pair. Encoding its arrival time modulo a fixed period gives nearly uniform raw words. The rate depends on pair collection and detection efficiencies and detector dead time. Conditioning intervals derived from the detection model suppress the dead-time distortion, leaving a small residual bias in the most significant bit (Figure~\ref{fig:bias}).

\begin{table}[htbp]
\centering
\caption{Comparison with arrival-time QRNGs that use a periodic timing reference. Rates are without post-processing, except for Nie \emph{et al.}, who apply Toeplitz hashing. The rate of the present work is the average measured rate of the 1-h data set; the loss-corrected projection is given in Table~\ref{tab:ideal_vs_exp}.}
\label{tab:comparison}
\footnotesize
\setlength{\tabcolsep}{3pt}
\begin{tabular}{llllr}
\toprule
Work & \makecell[lt]{Photon\\source} & \makecell[lt]{Time\\reference} & Encoding & \makecell[rt]{Rate\\(Mbps)} \\
\midrule
\noalign{\vskip 2pt}
\makecell[lt]{Nie \emph{et al.}\\\cite{niePracticalFastQuantum2014}} & \makecell[lt]{Attenuated\\CW laser\\diode} & \makecell[lt]{External clock,\\40.96-ns period} & \makecell[lt]{256 bins of\\160 ps} & \makecell[rt]{96} \\ \noalign{\vskip 6pt}
\makecell[lt]{Yan \emph{et al.}\\\cite{yanHighspeedQuantumrandomNumber2015}} & \makecell[lt]{Attenuated\\CW laser\\diode} & \makecell[lt]{Fixed period\\from a common\\start time} & \makecell[lt]{8 bits per\\photon} & \makecell[rt]{128} \\ \noalign{\vskip 6pt}
\makecell[lt]{Wang \emph{et al.}\\\cite{wangBiasFreeQuantumRandom2015}} & \makecell[lt]{Attenuated\\LED} & \makecell[lt]{External clock,\\51.84-ns period} & \makecell[lt]{256 of 320\\bins of 162 ps} & \makecell[rt]{up to 45} \\ \noalign{\vskip 6pt}
This work & \makecell[lt]{SPDC\\photon pairs} & \makecell[lt]{Detected\\photon-pair event} & \makecell[lt]{1024 bins of\\100 ps} & \makecell[rt]{3.81} \\
\bottomrule
\end{tabular}
\end{table}

Overall, the experimental and theoretical results indicate that the event-anchored arrival-time protocol produces low-bias random numbers without an external periodic timing reference or a randomness extractor. Furthermore, the event-driven Monte Carlo performance analysis indicates that substantially higher bit generation rates are achievable through improvements in the photon-pair collection and detection efficiency while preserving the same protocol architecture.

\section{Conclusion}

In this study, we proposed and experimentally implemented an event-anchored arrival-time quantum random number generator that does not require an external periodic timing reference. Instead of referencing photon arrivals to an external clock, randomly generated SPDC photon-pair detection events were used to establish the temporal reference for arrival-time encoding. By combining conditional event selection with detector-aware temporal conditioning, the proposed protocol produced raw random numbers with low measured bias without requiring a randomness extractor.

The SPDC-based QRNG averaged $3.809$ Mbps over the 1-h data set (six 10-min runs). Under a trusted-device model, the min-entropy is at least 9.99 bits per 10-bit word (99\% confidence). The raw output passed NIST SP 800-22 and Dieharder apart from one NIST statistic below its proportion threshold and one weak Dieharder result. A small residual bias was resolved in the most significant bit. The CAR from the same time tags confirmed that correlated pairs dominated throughout generation. For an adversary who knows all accidental coincidence times, the single-word min-entropy at nominal power is 8.38 bits. A model-based estimate gives 9.97 bits per word for long blocks with seeded extraction, which was not implemented. Across three pump powers, raw output statistics showed no statistically significant CAR dependence. Even with the known fraction doubled, the block estimate exceeded 9.5 bits per word, whereas the single-word value fell to 5.67 bits at 3.2 mW.

Experimental operation at higher coincidence rates and the event-driven Monte Carlo performance analysis further indicate that the achievable generation rate is limited by photon-pair collection and detection efficiency, detector dead time, and acquisition-hardware throughput. At a pump power of 3.2 mW, a random bit generation rate of $8.281$ Mbps was experimentally demonstrated, while the event-driven Monte Carlo analysis projects approximately 15 to 16 Mbps for the nominal photon-pair source under unit overall photon detection efficiency and the experimentally adopted 26-ns detector dead time. The loss-corrected high-pump-power analysis further indicates that detector dead time strongly constrains the projected bit-rate improvement between the two evaluated source-rate conditions. Consequently, further increases in the achievable generation rate are expected to require reduced detector dead time in addition to improved photon collection and detection efficiency.

The presented event-anchored architecture provides an alternative approach to time-based QRNGs in which both the temporal reference and the extracted randomness originate from the same quantum event stream, removing the need for an external periodic timing reference while producing low-bias random numbers.
\section*{Supporting Information}
The Supporting Information is appended after the references.

\section*{Acknowledgements}
This work was supported by the Hacettepe University Scientific Research Projects Coordination Unit (BAP) under Grant No.~22323 and by the Scientific and Technological Research Council of T\"urkiye (T\"UB\.{I}TAK) under the 3501 Career Development Program, Grant No.~124F222.

\section*{Conflict of Interest}
The authors declare no conflict of interest.

\section*{Data Availability Statement}
The data and analysis code that support the findings of this study are available from the corresponding author upon reasonable request.

\section*{Use of AI tools}
The large language model Claude (Anthropic) was used for language editing of the manuscript and the Supporting Information, for improving the style of the plots, and for cross-checking the statistical analysis. No experimental data were generated or altered by this tool. All text, figures, and quantitative results were reviewed and verified by the authors, who take full responsibility for the content.

\bibliographystyle{wileyadv}
\bibliography{references}

\clearpage


\section*{Supplementary material}

**Supporting Information**

# Event-Anchored Arrival-Time Quantum Random Number Generation Using Correlated Photon Pairs


Kaan Orhan[†,‡], Kübra Erturan[‡], Emre Çağlar[‡,§], Can Onur Öncü[†,‡], Ozan Arı[‡,*]

[†]Department of Electrical and Electronics Engineering, Middle East Technical University, 06800 Ankara, Türkiye
[‡]Institute of Nuclear Sciences, Hacettepe University, 06800 Ankara, Türkiye
[§]Physics Engineering Department, Hacettepe University, 06800 Ankara, Türkiye

[*]Corresponding author: ozanari@hacettepe.edu.tr


## S1. DETECTED PAIR-EVENT STREAM AND DETECTOR RESPONSE

The protocol operates on a time-ordered stream of detected photon-pair events obtained from coincidence matching between the D1 and D2 channels. Let the resulting pair timestamps be

$$\mathcal{T} = \{t_1, t_2, \ldots, t_N\}, \qquad t_{j+1} > t_j. \tag{S1}$$

The rate parameter $\lambda$ used below denotes the effective Poisson rate parameter inferred from the detected coincidence stream after accounting for dead-time censoring.

For an ideal continuous-wave source in the low-gain regime, the underlying pair-generation process is approximated as a homogeneous Poisson point process. Detector dead time modifies the observed event stream. For a nonparalyzable detector with dead time $D$, the interval between successive observed events is modeled as

$$X = D + Y, \tag{S2}$$

where $Y \sim \mathrm{Exp}(\lambda)$. The inter-event probability density is therefore

$$f_X(x) = \begin{cases} 0, & x < D, \\ \lambda e^{-\lambda(x-D)}, & x \geq D, \end{cases} \tag{S3}$$

and

$$\mathbb{E}[X] = D + \frac{1}{\lambda}. \tag{S4}$$

At a stationary observation time, the forward-recurrence density is

$$f_R(r) = \frac{1 - F_X(r)}{\mathbb{E}[X]} = \begin{cases} \dfrac{\lambda}{1 + \lambda D}, & 0 \leq r \leq D, \\ \dfrac{\lambda}{1 + \lambda D} e^{-\lambda(r-D)}, & r > D. \end{cases} \tag{S5}$$

Its survival function is

$$\mathbb{P}(R > r) = \begin{cases} \dfrac{1 + \lambda(D - r)}{1 + \lambda D}, & 0 \leq r \leq D, \\ \dfrac{e^{-\lambda(r-D)}}{1 + \lambda D}, & r > D. \end{cases} \tag{S6}$$

This equilibrium residual-life model is used only when the protocol state begins at a time that can be approximated as a stationary observation point of the detected renewal process. Where that condition is not satisfied, the corresponding analytical result is an approximation and is checked against the event-driven implementation.

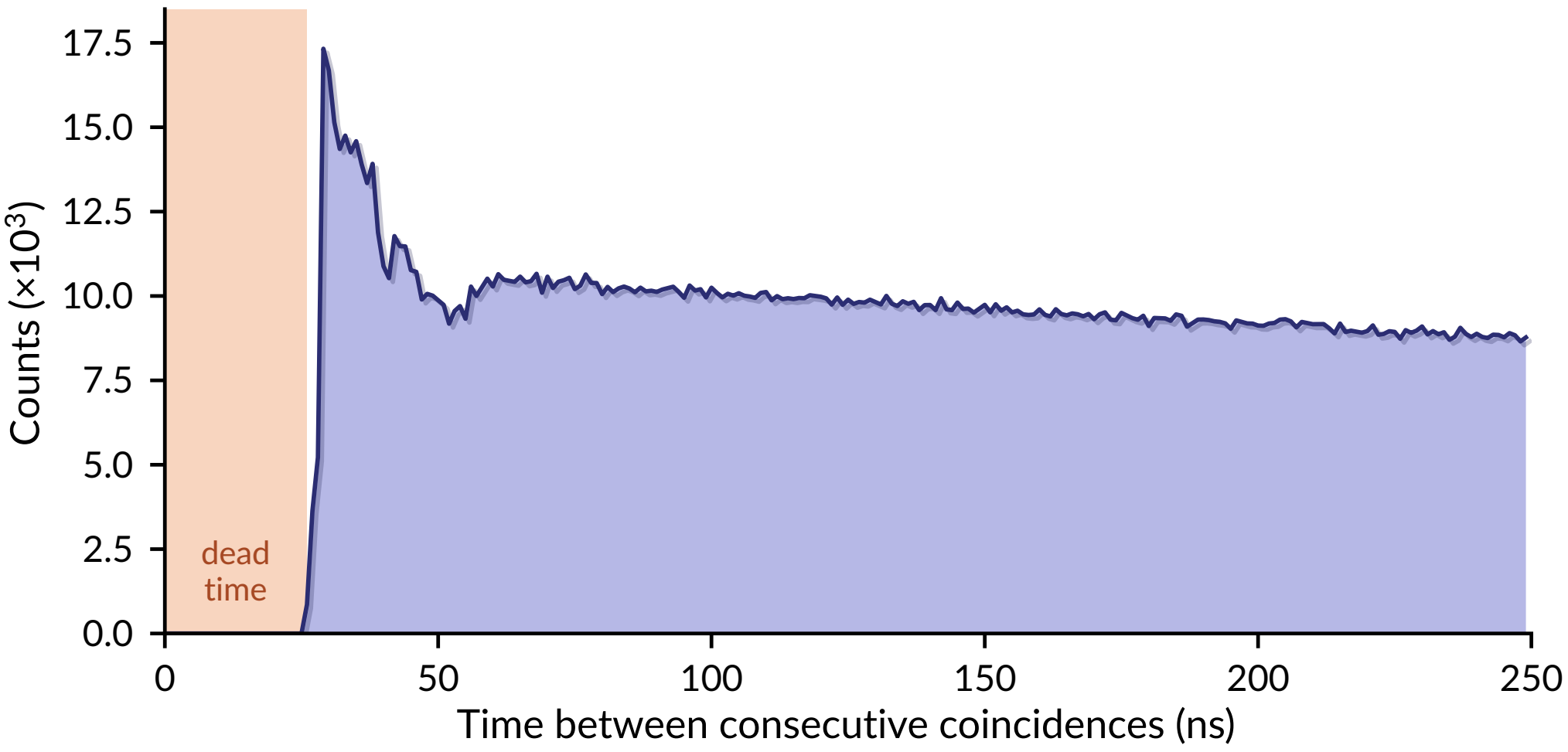


Figure S1. Inter-arrival-time distribution of detected coincidence events at high pump power. The suppression at short delay is governed by detector dead time and the event-selection procedure. The shaded region marks the 26-ns detector dead time.

## A. Detections following a coincidence

The renewal model above treats the detected coincidence stream alone. Single detections that follow a detected coincidence were examined separately in the first 60 s of run 5 of the nominal data set ($5.56 \times 10^7$ coincidences, single-count rates of 4.62 and 3.90 Mcps for D1 and D2) and in the 3.2-mW acquisition. For each detector, the delays from a coincidence to all later detections of the same detector were histogrammed and normalized to the stationary single-count rate of that detector, so that a value of one corresponds to detections uncorrelated with the coincidence. The result for the nominal acquisition is shown in Figure S2. Uncertainties are block-jackknife standard errors.

Each detector shows a narrow peak at the end of its dead time, at 23.2 ns (D1) and 27.0 ns (D2), which reaches 25 and 21 times the stationary rate in 100-ps bins. The excess integrated over the 4 ns after the onset amounts to 0.0234 (D1) and 0.0202 (D2) additional detections per coincidence at the nominal pump power and to 0.0503 and 0.0878 at 3.2 mW. Divided by the single-count rate, these values correspond to 5.1 and 5.2 ns at the nominal power and to 5.2 and 6.3 ns at 3.2 mW; the excess therefore scales with the count rate, as expected for twilight events, in which a photon absorbed while the detector recovers is registered at the end of the dead time [1]. A rate-independent afterpulsing contribution cannot be separated from it in these data. The same peaks, with nearly the same weight (0.0240 and 0.0203 per unpaired detection at the nominal pump power), follow detections that are not part of a coincidence, and histograms started at random times are flat, so the structure is a detector response and not a property of the photon pairs.

The first peak is followed by a second one near twice the dead time (45–50 ns, about 1.5 times the stationary rate in 1-ns bins), by a deficit of about 3% between 55 and 68 ns, and by a weaker structure of up to about $\pm 5\%$ near three times the dead time, which ends at about 75 ns. The front guard of 60 ns covers both peaks. Within the start termination trigger (60–86.09 ns after the anchor), the integrated deviation from the stationary rate is $(-4.2 \pm 0.5) \times 10^{-4}$ (D1) and $(0.1 \pm 0.4) \times 10^{-4}$ (D2) detections per coincidence, and at the start of the first effective period (86–87 ns) the normalized rate is $0.997 \pm 0.002$ (D1) and $1.002 \pm 0.002$ (D2). Averaged over the first 25.6 ns of the first effective period, the probability that a detector is within a dead time started by such a correlated detection exceeds its stationary value by $(3.7 \pm 0.3) \times 10^{-4}$ (D1) and $(5.1 \pm 0.3) \times 10^{-4}$ (D2). Only the first effective period after the anchor is affected, which contains about 9% of the extraction pairs at $T_{\text{eff}} = 102.4$ ns and 2% at $T_{\text{eff}} = 25.6$ ns (geometric estimate from the detected coincidence rate). The resulting change of the quarter-period fractions of the output is below $5 \times 10^{-5}$ and has the opposite first-to-last contrast to the measured asymmetry (Table S1); the anchor-correlated detections therefore do not account for that asymmetry.

# S2. EVENT-ANCHORED ARRIVAL-TIME EXTRACTION PROTOCOL

Each protocol cycle begins after either the completion of the end guard associated with the preceding terminating event, or the endpoint of the protocol on a successful iteration, whichever occurs last. The next eligible pair event

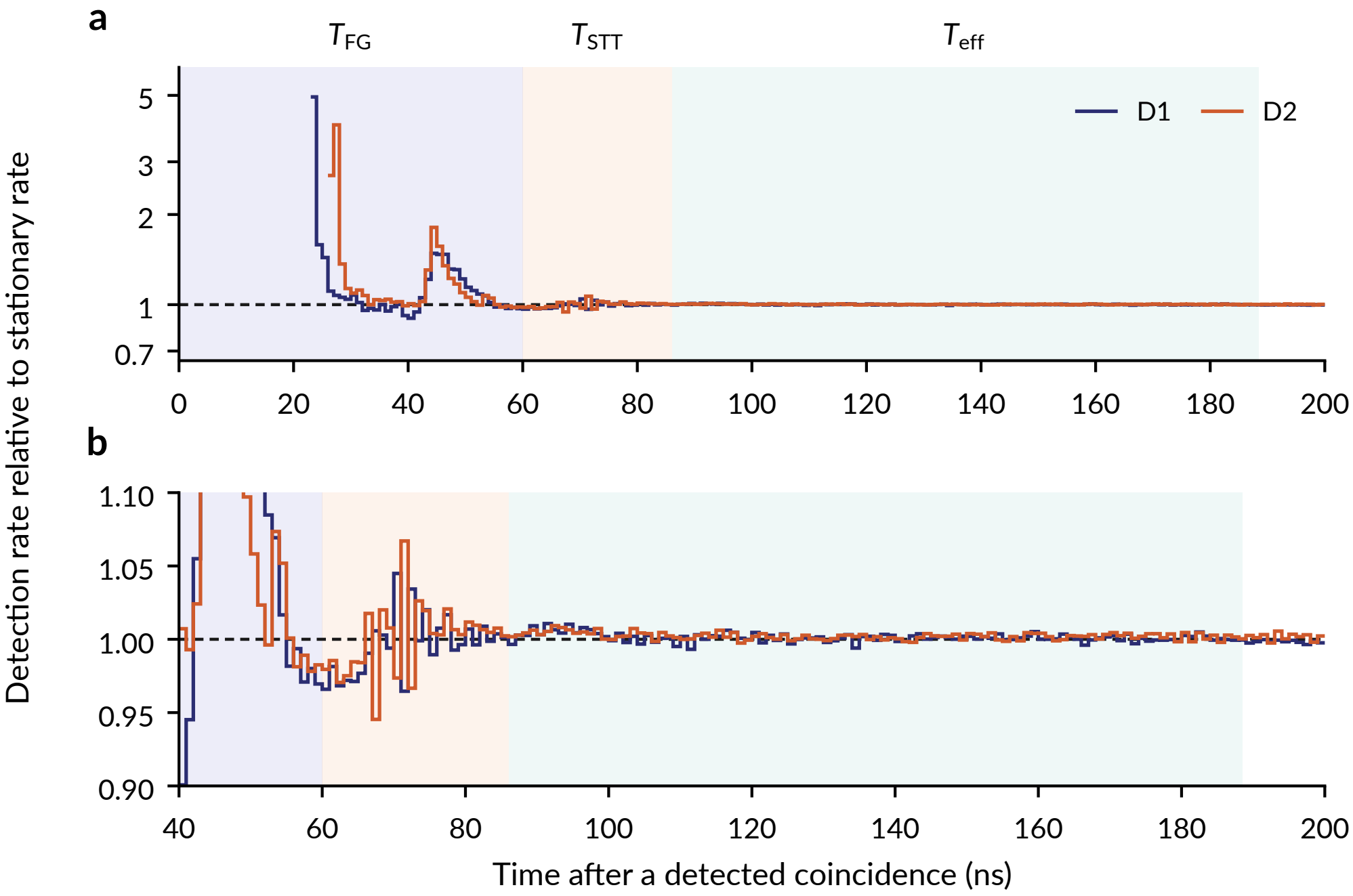


Figure S2. Detection rate of each detector after a detected coincidence in which it took part, relative to its stationary single-count rate (first 60 s of run 5 of the nominal data set, 1-ns bins). (a) Full range on a logarithmic scale; (b) enlarged view around the stationary rate. The shaded regions mark the front guard $T_{\mathrm{FG}}$, the start termination trigger $T_{\mathrm{STT}}$, and the first effective period $T_{\mathrm{eff}} = 102.4$ ns of the protocol, counted from the anchor. In 100-ps bins the first peaks reach 25 (D1) and 21 (D2) times the stationary rate.

is selected as the anchor. The protocol then proceeds through the following stages, which are drawn to scale in the protocol timeline of the main text and summarized as a flowchart in Figure S8:

1. **Front guard (FG):** a fixed interval $T_{\mathrm{FG}}$ following the anchor. Events in this interval do not generate a symbol, but they remain physical detector events and therefore affect the subsequent detector state.

2. **Start termination trigger (STT):** an interval of duration $T_{\mathrm{STT}}$. If an event occurs, the attempt terminates at that event and a new end guard begins from the same event.

3. **Effective periods:** consecutive intervals of duration $T_{\mathrm{eff}}$ are inspected. Empty periods are skipped. The first nonempty period becomes the candidate period.

4. **Multiplicity test:** the candidate is accepted only if it contains exactly one detected event. A second event terminates the attempt immediately at the second event.

5. **End termination trigger (ETT):** after a one-event candidate, the stream is monitored for $T_{\mathrm{ETT}}$. Any event in ETT rejects the candidate and terminates the attempt at that event.

6. **End guard (EG):** after the last event considered inside the protocol, whether it is in STT, the candidate period, or ETT, a quiet interval of duration $T_{\mathrm{EG}}$ is applied. If the EG endpoint occurs after the endpoint of the protocol, the anchor search begins at the end of EG.

The explicit application of EG after an STT event is essential. Omitting this branch allows a new anchor to be selected before the required quiet interval has elapsed and changes both the output distribution and the protocol rate.

## A. Arrival-time mapping and bit encoding

Let $t_a$ denote the anchor timestamp. The beginning of the first effective period is

$$t_s = t_a + T_{\mathrm{FG}} + T_{\mathrm{STT}}. \tag{S7}$$

If the accepted candidate event occurs at time $t_i$, its relative arrival time within the candidate period is

$$t_{\mathrm{r}} = (t_i - t_s) \bmod T_{\mathrm{eff}}, \qquad 0 \leq t_{\mathrm{r}} < T_{\mathrm{eff}}. \tag{S8}$$

For bin width $\Delta t$, the number of complete time bins is

$$M = \left\lfloor \frac{T_{\mathrm{eff}}}{\Delta t} \right\rfloor. \tag{S9}$$

Only the usable interval

$$T_{\mathrm{use}} = M \Delta t \tag{S10}$$

is mapped to symbols. Candidate events satisfying $T_{\mathrm{use}} \leq t_{\mathrm{r}} < T_{\mathrm{eff}}$ are rejected so that no incomplete temporal bin contributes to the output. For $0 \leq t_{\mathrm{r}} < T_{\mathrm{use}}$, the raw bin index, denoted $t_{en}$ in the main text, is

$$j = \left\lfloor \frac{t_{\mathrm{r}}}{\Delta t} \right\rfloor, \qquad j \in \{0, \ldots, M - 1\}. \tag{S11}$$

The number of directly encoded bits, denoted $N$ in the main text, is

$$B = \lfloor \log_2 M \rfloor. \tag{S12}$$

If $M \neq 2^B$, only the first $2^B$ bins are retained and symbols with $j \geq 2^B$ are rejected. This rejection must be applied before both saving and statistical analysis so that the stored and analyzed bitstreams are identical.

## S3. DEAD-TIME-INDUCED ARRIVAL-TIME BIAS AND CONDITIONING

### A. Ideal conditional arrival-time distribution

For a homogeneous Poisson process, conditioned on exactly one event in an interval of duration $T$, the event location is uniform:

$$F_{t_{\mathrm{r}}}(\tau) = \mathbb{P}(t_{\mathrm{r}} \leq \tau \mid N(T) = 1) = \frac{\tau}{T}, \qquad 0 \leq \tau \leq T, \tag{S13}$$

and

$$f_{t_{\mathrm{r}}}(\tau) = \frac{1}{T}. \tag{S14}$$

The protocol guards and termination triggers are introduced to recover this conditional uniformity from a dead-time-limited detected stream.

### B. Early dead-time bias

Suppose an effective period begins at a stationary observation time. The detector is active with probability

$$P_{\mathrm{A}} = \frac{1}{1 + \lambda D} \tag{S15}$$

and is within dead time with probability

$$P_{\mathrm{B}} = \frac{\lambda D}{1 + \lambda D}. \tag{S16}$$

Conditioned on the blocked state, the residual dead time is uniform on $[0, D]$. The joint density for observing one detected event at $\tau$ and no later detected event in $[\tau, T]$ is

$$g(\tau) = \frac{\lambda e^{-\lambda T}}{1 + \lambda D} e^{\lambda \min(\tau, D)}. \tag{S17}$$

The normalized conditional density is

$$f_{\text{early}}(\tau) = \frac{e^{\lambda \min(\tau, D)}}{Z(T, D)}, \tag{S18}$$

where

$$Z(T, D) = \int_0^T e^{\lambda \min(u, D)} \, du. \tag{S19}$$

For $T > D$,

$$Z(T, D) = \frac{e^{\lambda D} - 1}{\lambda} + (T - D)e^{\lambda D}. \tag{S20}$$

Hence

$$f_{\text{early}}(\tau) = \begin{cases} \dfrac{e^{\lambda \tau}}{\dfrac{e^{\lambda D} - 1}{\lambda} + (T - D)e^{\lambda D}}, & 0 \le \tau \le D, \\ \dfrac{e^{\lambda D}}{\dfrac{e^{\lambda D} - 1}{\lambda} + (T - D)e^{\lambda D}}, & D < \tau \le T. \end{cases} \tag{S21}$$

The density increases over the first dead-time interval and becomes constant thereafter. The front guard and STT reduce this early-period distortion by preventing the candidate effective period from beginning while the detector has an uncontrolled residual dead time.

### C. Late dead-time bias

A single event near the end of an effective period can conceal an additional event because the detector remains inactive during part of the remaining interval. If no ETT is applied, the acceptance probability therefore depends on the event location. For an event in the final interval of width $D$, the detector is blind for the rest of the effective period, and the event is accepted only if the preceding interval of duration $\tau > T - D$ is free of events; late events are therefore accepted less often than earlier ones.

For $D < T$, the unnormalized accepted-event density is

$$h(\tau) = \begin{cases} \lambda e^{-\lambda(T - D)}, & 0 \le \tau < T - D, \\ \lambda e^{-\lambda \tau}, & T - D \le \tau \le T. \end{cases} \tag{S22}$$

The first branch corresponds to event locations for which the remaining detector-active portion has duration $T - \tau - D$. In the final interval of width $D$, uniqueness cannot be verified from the effective period alone. The ETT extends the observation after the candidate period and removes this location-dependent acceptance whenever its duration is sufficient for the relevant residual dead time.

## S4. DISTRIBUTIONS OBTAINED WITH INCOMPLETE CONDITIONING

The following distributions (Figures S3, S4, and S5) were obtained from the same full 1-h data set using selected conditioning configurations with $T_{\text{eff}} = 102.4$ ns. These distributions illustrate the progressive suppression of detector-induced arrival-time bias as the guard and termination-test conditions are introduced. Without the ETT, the counts fall over the final $\approx$20–25 ns of the effective period, the late deficit described in Section S3; with the ETT this deficit is removed, and the remaining structure is confined to the first $\approx$15 ns, where the STT acts.

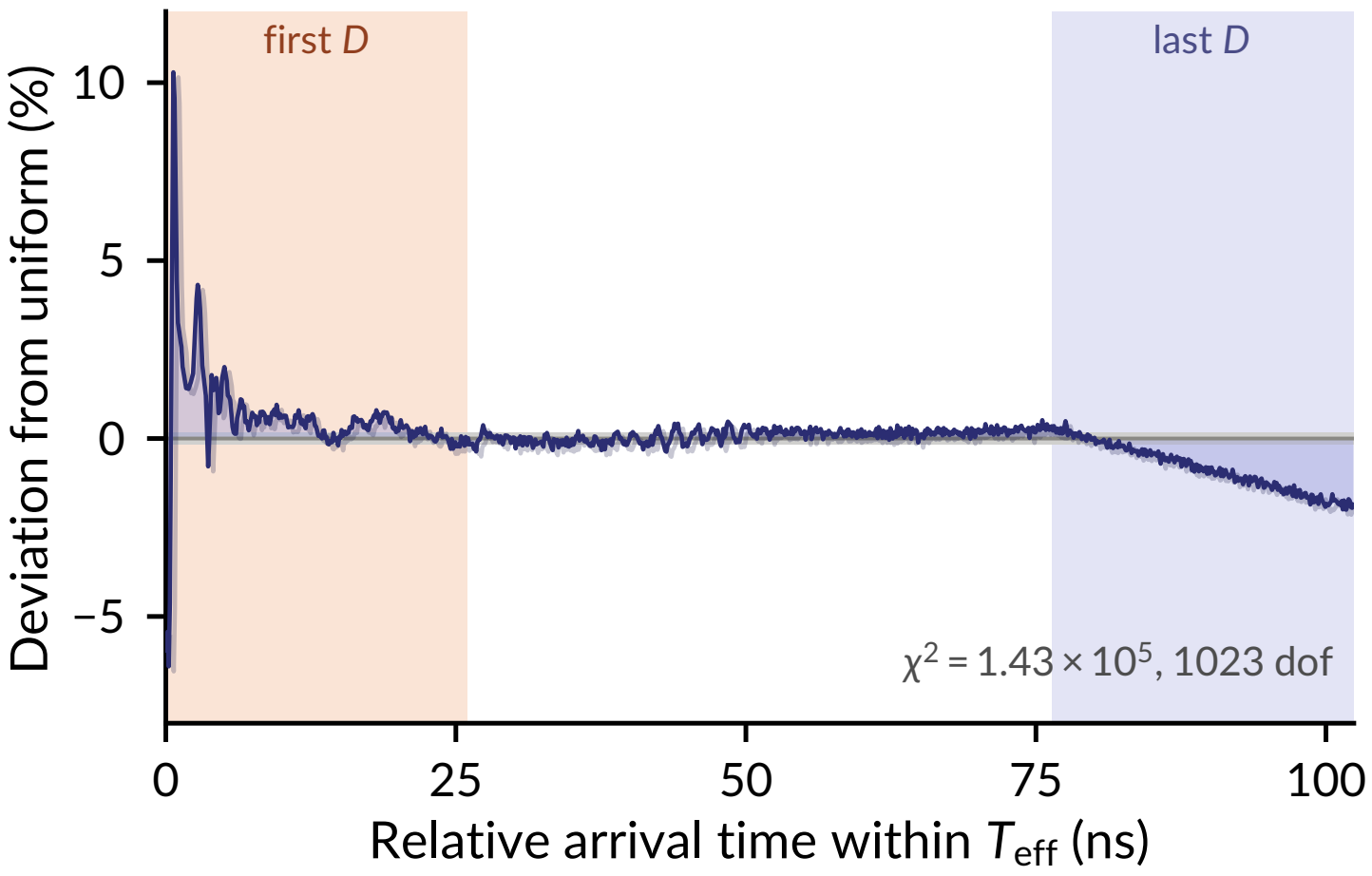


Figure S3. Extracted time-bin distribution obtained using short guard intervals, $T_{\text{FG}} = T_{\text{EG}} = 26$ ns, with $T_{\text{eff}} = 102.4$ ns. Each 100-ps bin count of the full 1-h output is shown as its deviation from the uniform expectation; the gray band marks $\pm 2$ standard errors of a uniform bin count, and the shaded regions the first and last dead time $D = 26$ ns of the effective period. $\chi^2 = 1.43 \times 10^5$ for 1023 degrees of freedom.

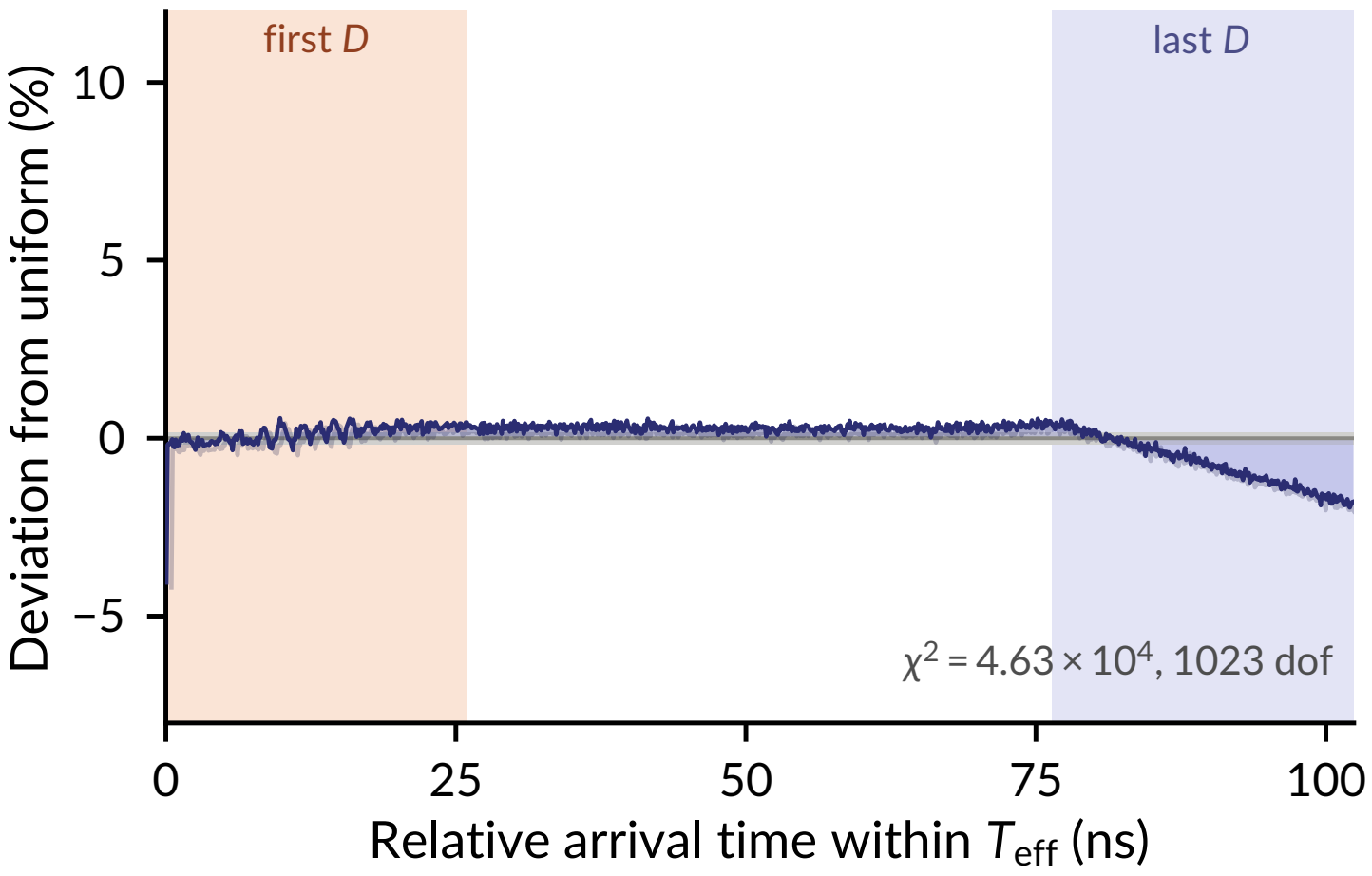


Figure S4. Extracted time-bin distribution obtained using long guard intervals, $T_{\text{FG}} = T_{\text{EG}} = 60$ ns, with $T_{\text{eff}} = 102.4$ ns. Each 100-ps bin count of the full 1-h output is shown as its deviation from the uniform expectation; the gray band marks $\pm 2$ standard errors of a uniform bin count, and the shaded regions the first and last dead time $D = 26$ ns of the effective period. $\chi^2 = 4.63 \times 10^4$ for 1023 degrees of freedom.

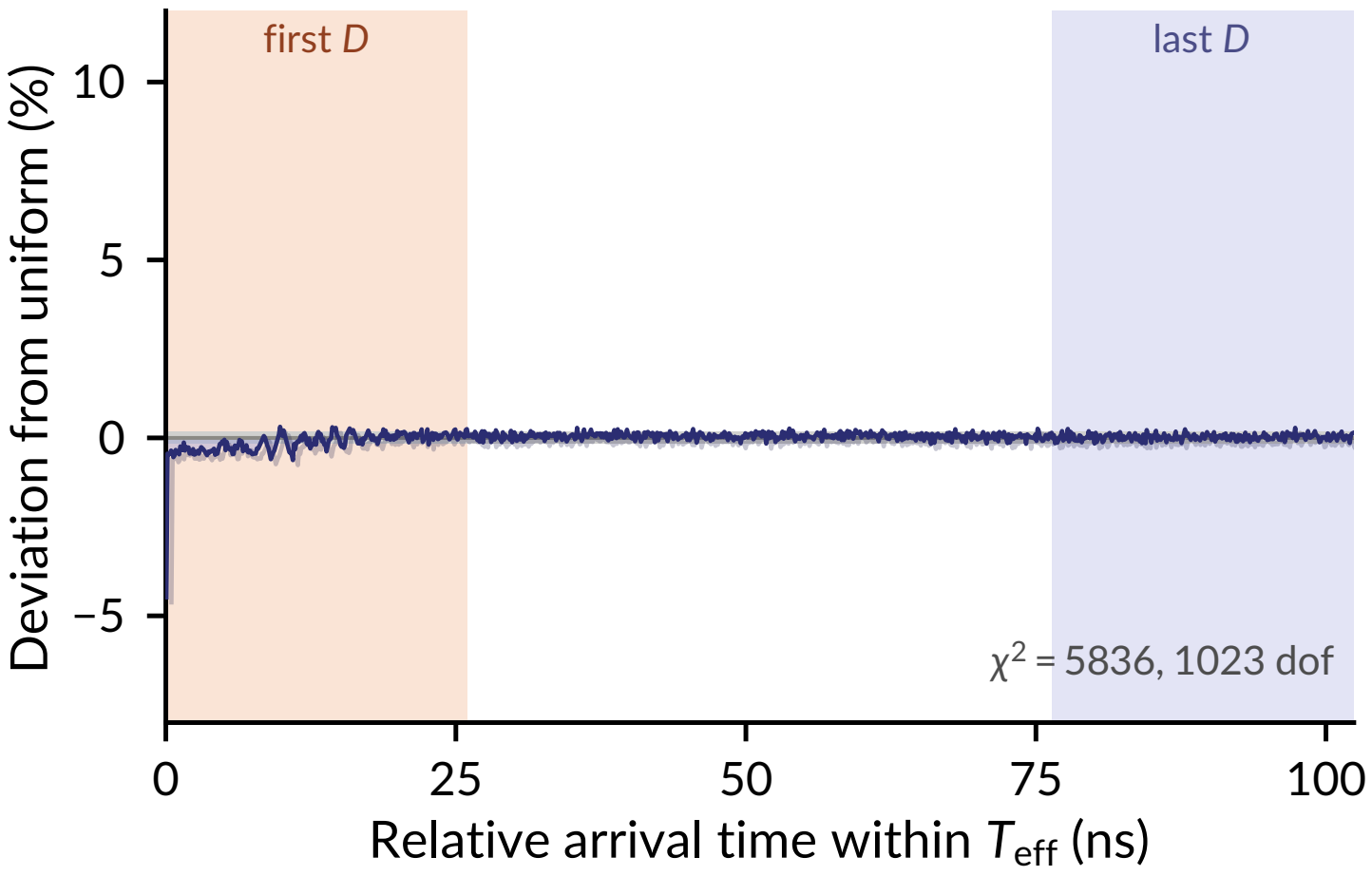


Figure S5. Extracted time-bin distribution obtained using long guard intervals, $T_{\text{FG}} = T_{\text{EG}} = 60$ ns, together with the end termination trigger $T_{\text{ETT}} = 30$ ns, with $T_{\text{eff}} = 102.4$ ns. Each 100-ps bin count of the full 1-h output is shown as its deviation from the uniform expectation; the gray band marks $\pm 2$ standard errors of a uniform bin count, and the shaded regions the first and last dead time $D = 26$ ns of the effective period. $\chi^2 = 5.84 \times 10^3$ for 1023 degrees of freedom. The complete protocol gives $\chi^2 = 1088.8$ ($p = 0.075$).

## S5. STATISTICAL EVALUATION OF THE OUTPUT SEQUENCE

The statistical tests are applied to the post-rejection bitstream that forms the generator output. For each conditioning configuration, the full 1-h data set was processed with the same $T_{\text{eff}} = 102.4$ ns, bin width, and 10-bit encoding, and the outputs of the six 10-min runs were joined in acquisition order into one file, with the 10-bit words kept intact across run boundaries. A single standard Dieharder run (v3.31.1, `dieharder -a`) was applied to each file, and the NIST SP 800-22 suite (STS 2.1.2) was applied to 100 sequences of $10^6$ bits taken from the start of each file at $\alpha = 0.01$. These tests identify detectable nonrandom structure in a finite sequence. The min-entropy of the complete-protocol output is estimated separately in the main text.

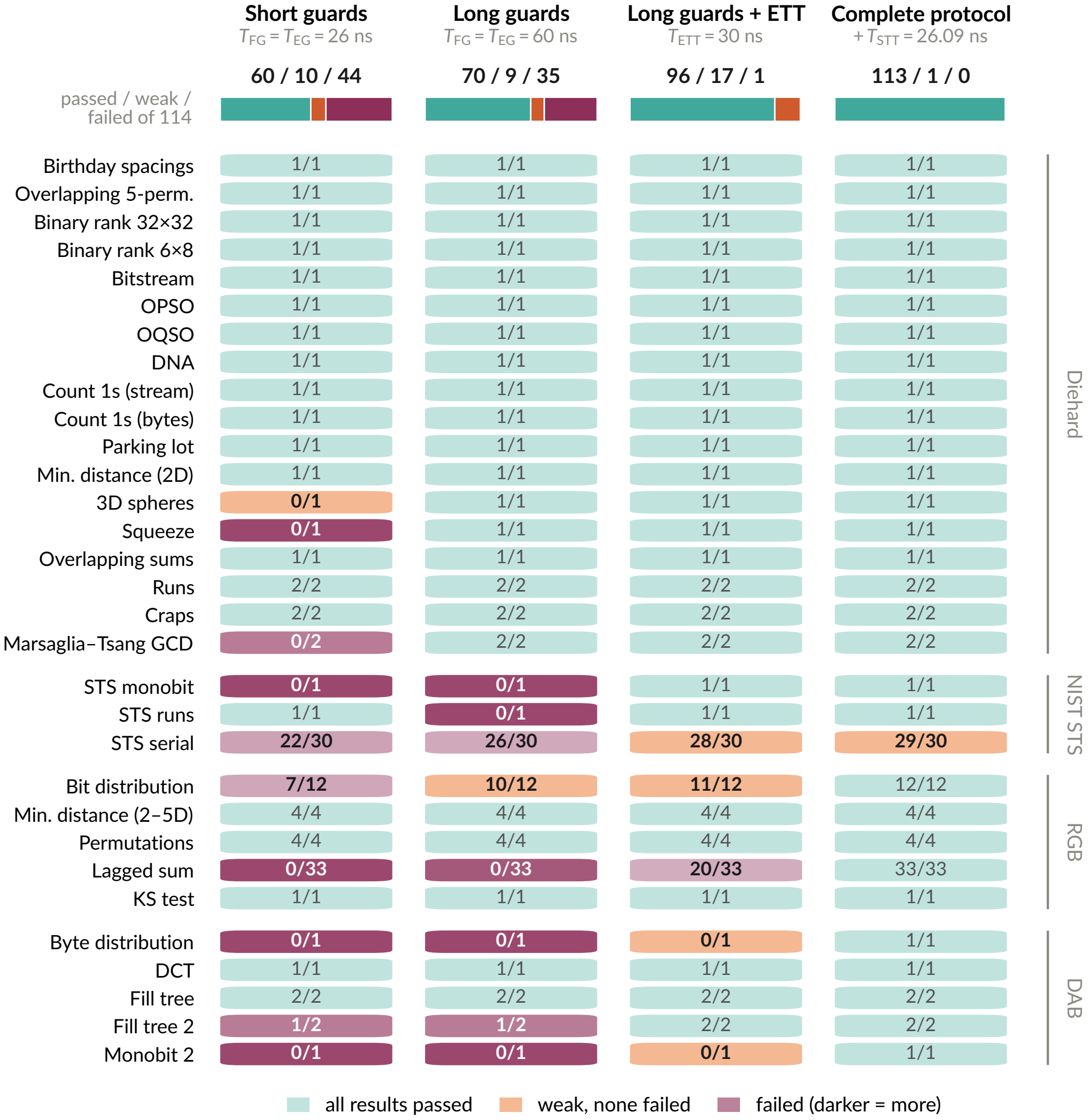

| | | Short guards<br>$T_{\text{FG}} = T_{\text{EG}} = 26$ ns | Long guards<br>$T_{\text{FG}} = T_{\text{EG}} = 60$ ns | Long guards + ETT<br>$T_{\text{ETT}} = 30$ ns | Complete protocol<br>$+\,T_{\text{STT}} = 26.09$ ns |
|---|---|---|---|---|---|
| | passed / weak / failed of 114 | **60 / 10 / 44** | **70 / 9 / 35** | **96 / 17 / 1** | **113 / 1 / 0** |
| Diehard | Birthday spacings | 1/1 | 1/1 | 1/1 | 1/1 |
| | Overlapping 5-perm. | 1/1 | 1/1 | 1/1 | 1/1 |
| | Binary rank 32×32 | 1/1 | 1/1 | 1/1 | 1/1 |
| | Binary rank 6×8 | 1/1 | 1/1 | 1/1 | 1/1 |
| | Bitstream | 1/1 | 1/1 | 1/1 | 1/1 |
| | OPSO | 1/1 | 1/1 | 1/1 | 1/1 |
| | OQSO | 1/1 | 1/1 | 1/1 | 1/1 |
| | DNA | 1/1 | 1/1 | 1/1 | 1/1 |
| | Count 1s (stream) | 1/1 | 1/1 | 1/1 | 1/1 |
| | Count 1s (bytes) | 1/1 | 1/1 | 1/1 | 1/1 |
| | Parking lot | 1/1 | 1/1 | 1/1 | 1/1 |
| | Min. distance (2D) | 1/1 | 1/1 | 1/1 | 1/1 |
| | 3D spheres | **0/1** | 1/1 | 1/1 | 1/1 |
| | Squeeze | **0/1** | 1/1 | 1/1 | 1/1 |
| | Overlapping sums | 1/1 | 1/1 | 1/1 | 1/1 |
| | Runs | 2/2 | 2/2 | 2/2 | 2/2 |
| | Craps | 2/2 | 2/2 | 2/2 | 2/2 |
| | Marsaglia–Tsang GCD | **0/2** | 2/2 | 2/2 | 2/2 |
| NIST STS | STS monobit | **0/1** | **0/1** | 1/1 | 1/1 |
| | STS runs | 1/1 | **0/1** | 1/1 | 1/1 |
| | STS serial | **22/30** | **26/30** | **28/30** | **29/30** |
| RGB | Bit distribution | **7/12** | **10/12** | **11/12** | 12/12 |
| | Min. distance (2–5D) | 4/4 | 4/4 | 4/4 | 4/4 |
| | Permutations | 4/4 | 4/4 | 4/4 | 4/4 |
| | Lagged sum | **0/33** | **0/33** | **20/33** | 33/33 |
| | KS test | 1/1 | 1/1 | 1/1 | 1/1 |
| DAB | Byte distribution | **0/1** | **0/1** | **0/1** | 1/1 |
| | DCT | 1/1 | 1/1 | 1/1 | 1/1 |
| | Fill tree | 2/2 | 2/2 | 2/2 | 2/2 |
| | Fill tree 2 | **1/2** | **1/2** | 2/2 | 2/2 |
| | Monobit 2 | **0/1** | **0/1** | **0/1** | 1/1 |



Figure S6. Dieharder results for the four conditioning configurations applied to the same 1-h data set. Each cell gives the number of passed results out of the results reported by that test; the color marks whether all passed, some were `WEAK` ($p < 0.005$ or $p > 0.995$) with none failed, or some `FAILED` ($p < 10^{-6}$ or $p > 1 - 10^{-6}$), with darker cells for a larger failed fraction. The bars at the top give the passed, weak and failed counts of the 114 results for each configuration.

The incomplete conditioning configurations retain detectable nonrandom structure. The short-guard and long-guard outputs fail 44 and 35 of the 114 Dieharder results, respectively, predominantly in the monobit, serial, bit-distribution, lagged-sum, and byte-distribution tests, which respond to the bit biases listed in the main text (Figure S6). Adding the ETT removes all but one failure (`rgb_lagged_sum` with lag 4, $p = 4 \times 10^{-8}$), whereas 17 results remain WEAK. The complete-protocol output gives 113 PASSED and one WEAK result (main text). The NIST SP 800-22 tests are less sensitive to these biases because each statistic is evaluated on sequences of $10^6$ bits: the short-guard output passes 184 of the 188 test statistics, the long-guard and long-guard-plus-ETT outputs pass all 188, and the complete-protocol

output passes 187, as shown in Figure S7.

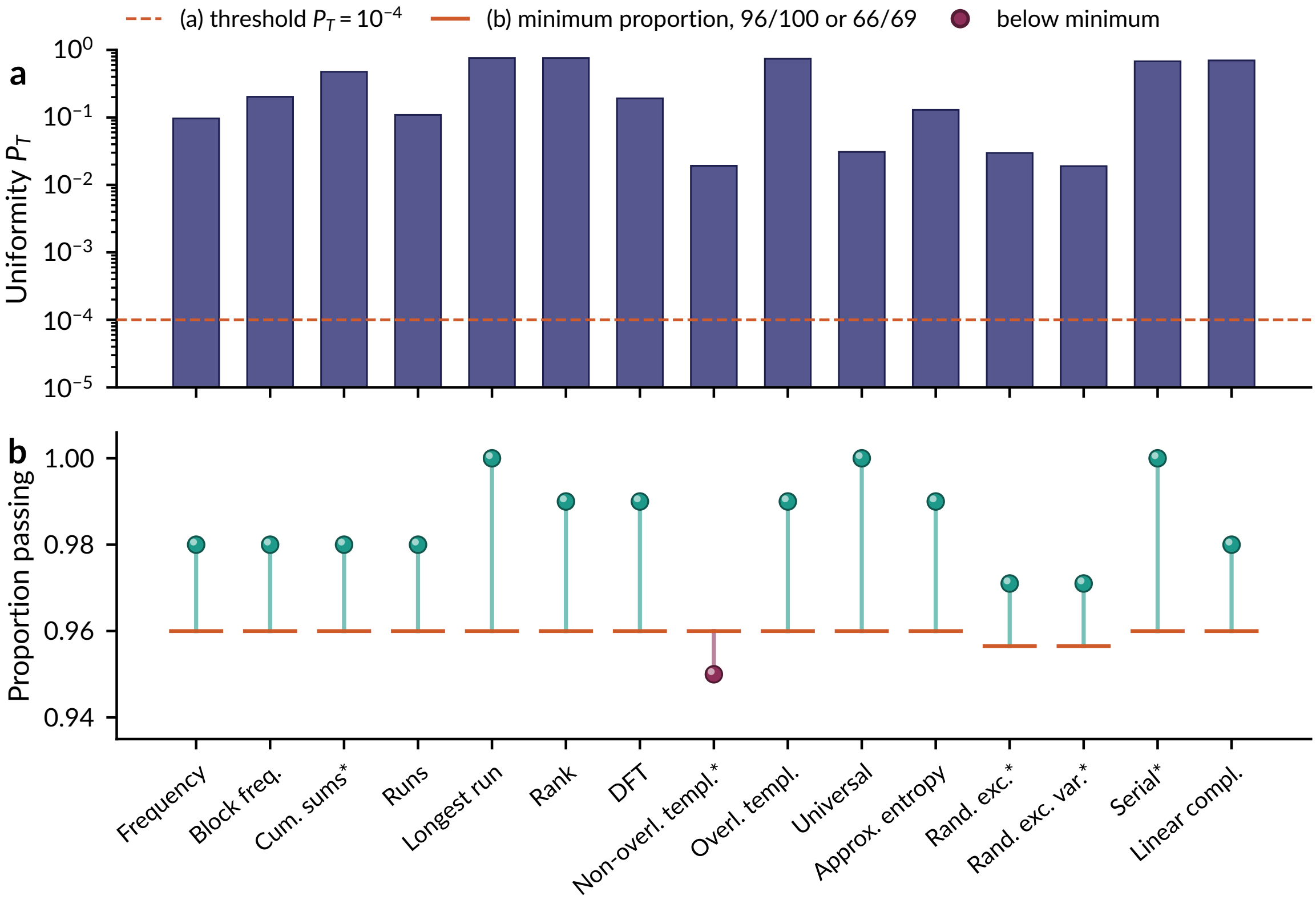


Figure S7. NIST SP 800-22 results for the output of the complete conditioning protocol (100 sequences of $10^6$ bits, $\alpha = 0.01$), one entry per test. (a) Second-level uniformity $P_T$; the dashed line marks the NIST threshold $10^{-4}$. (b) Proportion of passing sequences; the orange ticks mark the minimum required, 96/100, or 66/69 for the random-excursion tests, which use the 69 eligible sequences. Tests marked * report several statistics (cumulative sums 2, non-overlapping template 148, random excursions 8, random excursions variant 18, serial 2), and the worst case is shown. The single statistic below its threshold, a non-overlapping template test with 95/100, is shown in red.

For a measured fraction $\hat{p}_1$ of ones at bit position $j$, the quantity

$$\widehat{H}_{\min,j} = -\log_2[\max(\hat{p}_1, 1 - \hat{p}_1)] \tag{S23}$$

is reported only as an empirical bias-based estimate per bit. It does not include finite-size corrections, temporal correlations, detector side information, or smooth-min-entropy analysis.

## A. Output statistics at $T_{\text{eff}} = 25.6$ ns

The complete protocol was also applied to the full 1-h data set with $T_{\text{eff}} = 25.6$ ns (256 bins of 100 ps, 8-bit words) and the same conditioning intervals, the operating point at which the loss-corrected projection of the main text reaches its maximum. Table S1 compares the output statistics with those of the 10-bit output at $T_{\text{eff}} = 102.4$ ns. The word distribution is consistent with uniformity in both cases, no serial correlation is resolved, and a small bit bias is statistically resolved in both. The asymmetry between the first and last quarters of the effective period has opposite signs at the two periods.

Table S1. Output statistics of the full 1-h data set processed with $T_{\text{eff}} = 25.6$ ns (8-bit words) and $T_{\text{eff}} = 102.4$ ns (10-bit words), with identical conditioning intervals. The min-entropy bound is the Bonferroni-corrected one-sided 99% bound of the most common word value; the quarter excesses are relative to the uniform expectation, with their significance in standard errors.

| Quantity | 25.6 ns, 8 bits | 102.4 ns, 10 bits |
| --- | --- | --- |
| Words | $1.433 \times 10^{9}$ | $1.371 \times 10^{9}$ |
| Raw bit rate (Mbps) | 3.185 | 3.809 |
| Average absolute bit bias | $0.188 \times 10^{-4}$ | $0.201 \times 10^{-4}$ |
| Sum of squared bit-bias $z$ values | 28.0 (8 dof) | 36.0 (10 dof) |
| $p$-value of the bit-bias test | $4.7 \times 10^{-4}$ | $8.5 \times 10^{-5}$ |
| Word-distribution $\chi^2$ | 281.6 (255 dof) | 1088.8 (1023 dof) |
| $p$-value of the word-distribution test | 0.12 | 0.075 |
| $H_{\text{min}}$ bound (bits per word) | 7.9957 | 9.9902 |
| Lag-1 word correlation ($10^{-5}$) | $1.1 \pm 2.6$ | $6.0 \pm 2.7$ |
| First-quarter excess (ppm) | $-141$ ($-3.1$) | $+99$ ($+2.1$) |
| Last-quarter excess (ppm) | $+225$ ($+4.9$) | $-267$ ($-5.7$) |

## S6. PROTOCOL PERFORMANCE MODEL

### A. Event-driven Monte Carlo implementation

The extraction protocol contains several event-dependent branches with variable durations, including the start termination trigger, repeated effective periods, end termination trigger, and end guard. The stochastic timing of these branches complicates the derivation of a single closed-form expression for the extraction-protocol performance. Consequently, an event-driven Monte Carlo simulation was developed to reproduce the protocol directly. The simulator generates artificial coincidence streams by Monte Carlo sampling [2] and processes them using the same extraction protocol. The duration of each protocol cycle and the number of successful cycles are accumulated to estimate the bit generation rate under the specified protocol conditions.

The artificial coincidence stream is generated from a Poisson arrival process with rate parameter $\lambda$. A single effective nonparalyzable dead time of $D = 26$ ns is imposed after each accepted coincidence event; arrivals occurring during this interval are rejected without extending the dead time. Consequently, the inter-arrival time $X$ between successive accepted coincidence events follows the renewal-process model introduced in Section S1,

$$X = D + Y, \qquad Y \sim \text{Exp}(\lambda).$$

Thus, $\lambda$ denotes the dead-time-corrected rate parameter of the underlying Poisson arrival process, whereas the accepted simulated coincidence stream contains the corresponding dead-time-induced minimum inter-event separation.

The effective dead-time parameter $D = 26$ ns is the same value used in the renewal-process description of the detected coincidence stream and in the experimental extraction analysis. It should be distinguished from the channel-specific dead times reconstructed directly from the D1 and D2 timestamps in Section S7, which are used for the data-driven detector live-time and loss corrections. The simulated coincidence stream is then processed using the event-driven extraction algorithm described above. Each cycle consists of an anchor-search procedure, front guard, start termination trigger, repeated effective-period evaluation, multiplicity rejection, end termination trigger, and end guard. The protocol state machine is therefore reproduced directly in the simulator. The extraction-pair rate is estimated from the number of successful cycles $N_{\text{suc}}$ and the accumulated duration of all simulated cycles:

$$R_{\text{ext}} = \frac{N_{\text{suc}}}{\sum_{i=1}^{N_{\text{cyc}}} T_i} \tag{S24}$$

where $R_{\text{ext}}$ is the successful extraction-pair rate, $N_{\text{cyc}}$ is the number of simulated cycles, and $T_i$ is the duration of the $i$th cycle. The bit rate is then obtained by multiplying the extraction-pair rate by the number of bits $B$ generated per accepted extraction pair:

$$R_B = B R_{\text{ext}}. \tag{S25}$$

Each simulation was performed over $10^6$ protocol cycles to reduce Monte Carlo sampling fluctuations. Simulation convergence was evaluated over 15 independent runs for $T_{\text{eff}}$ values ranging from 25.6 ns to 179.2 ns in increments of

25.6 ns. The simulated extraction-pair rates exhibited a maximum deviation of $\pm 0.0055$ Mcps from their corresponding mean values.

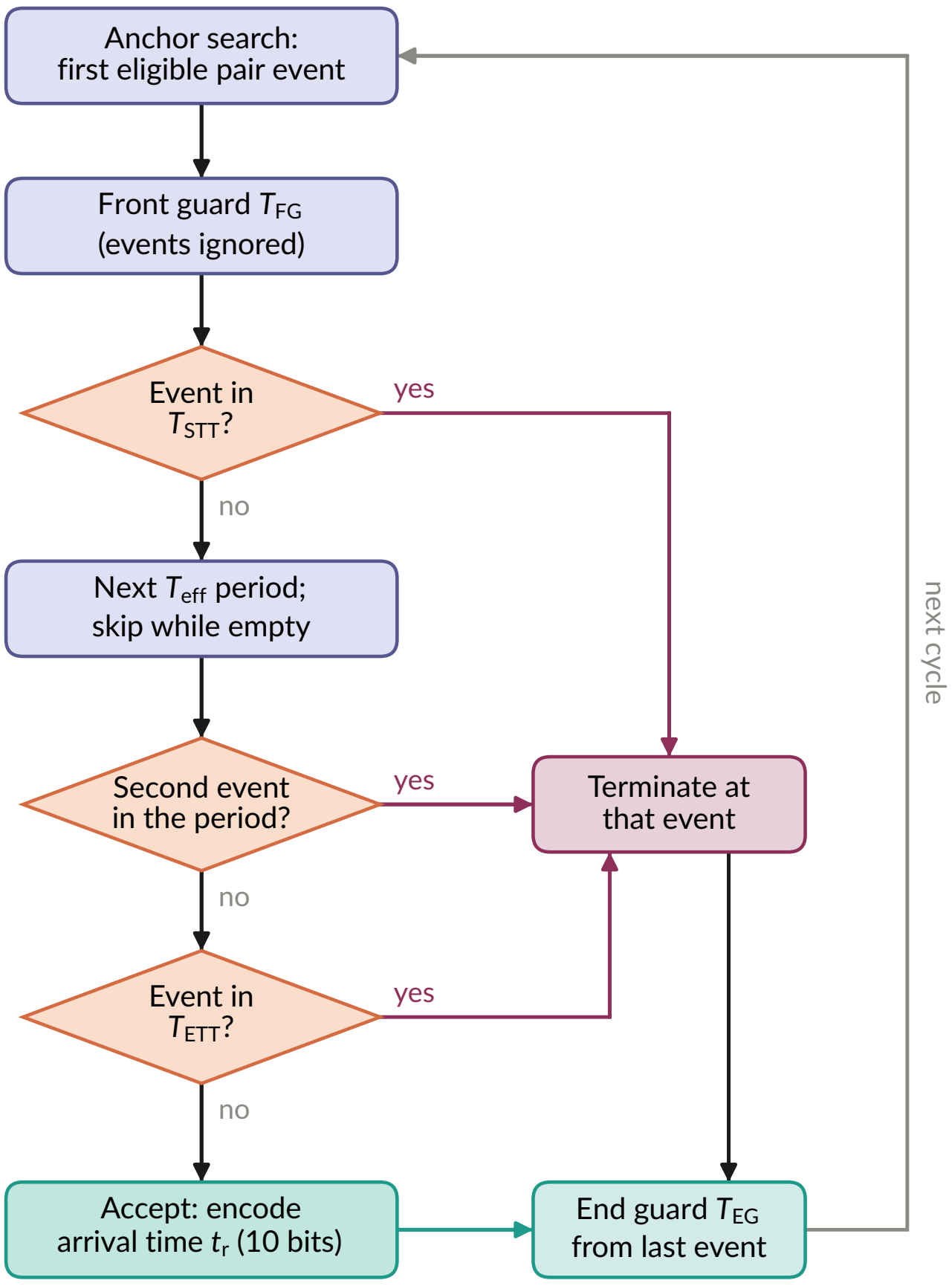


Figure S8. Flowchart of one cycle of the event-anchored extraction protocol. Every rejection terminates the cycle at the event that caused it; both accepted and terminated cycles end with the end guard $T_{\mathrm{EG}}$, counted from the last event considered, before the next anchor search.

## B. Comparison with measured performance

The measured bit rate is determined directly from the final retained bit count and the acquisition duration:

$$R_{B,\mathrm{meas}} = \frac{N_{\mathrm{bits}}}{T_{\mathrm{acq}}}. \tag{S26}$$

The acquisition duration is obtained from the timestamp span rather than from a hard-coded filename or nominal setting. Simulated and measured rates are compared only after the same FG, STT, effective-period, ETT, EG, dead-time, bin-width, and symbol-rejection rules are used in both cases. To evaluate the accuracy of the simulation model, two complementary comparisons are performed. In the first comparison, experimentally obtained coincidence sequences are replayed through the simulator's extraction algorithm to verify agreement between the two implementations. The nominal-power validation uses a 1-min excerpt of a nominal run with a dead-time-corrected coincidence-rate parameter of 0.949 Mcps, whereas the high-power validation uses the 15-s high-pump-power acquisition with a corresponding rate parameter of 2.422 Mcps. The results are shown in Figures S9 and S10.

Next, artificially generated coincidence streams with rate parameters corresponding to the experimental acquisitions were processed using the stochastic model and compared with the experimental results to evaluate the predictive Monte Carlo performance model. For these validation comparisons, the number of encoded bits per accepted extraction pair was intentionally held fixed while $T_{\mathrm{eff}}$ was varied. The 7-bit scans therefore begin at $T_{\mathrm{eff}} = 12.8$ ns, whereas the

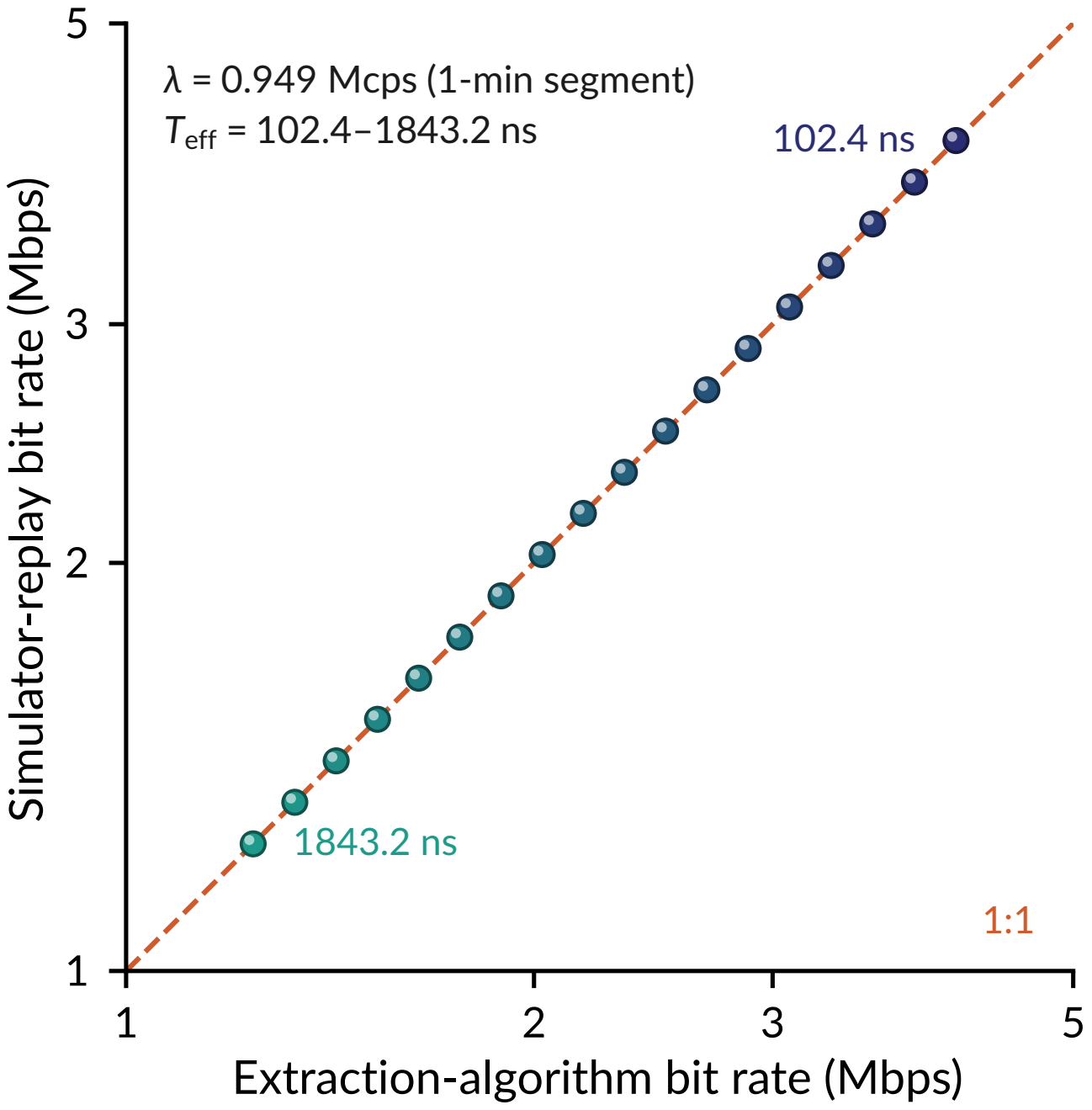


Figure S9. Comparison of the bit generation rates obtained using the extraction algorithm and simulator replay for the same measured coincidence stream. The selected 1-min excerpt has a dead-time-corrected coincidence-rate parameter of 0.949 Mcps, with 10 bits generated per accepted extraction pair.

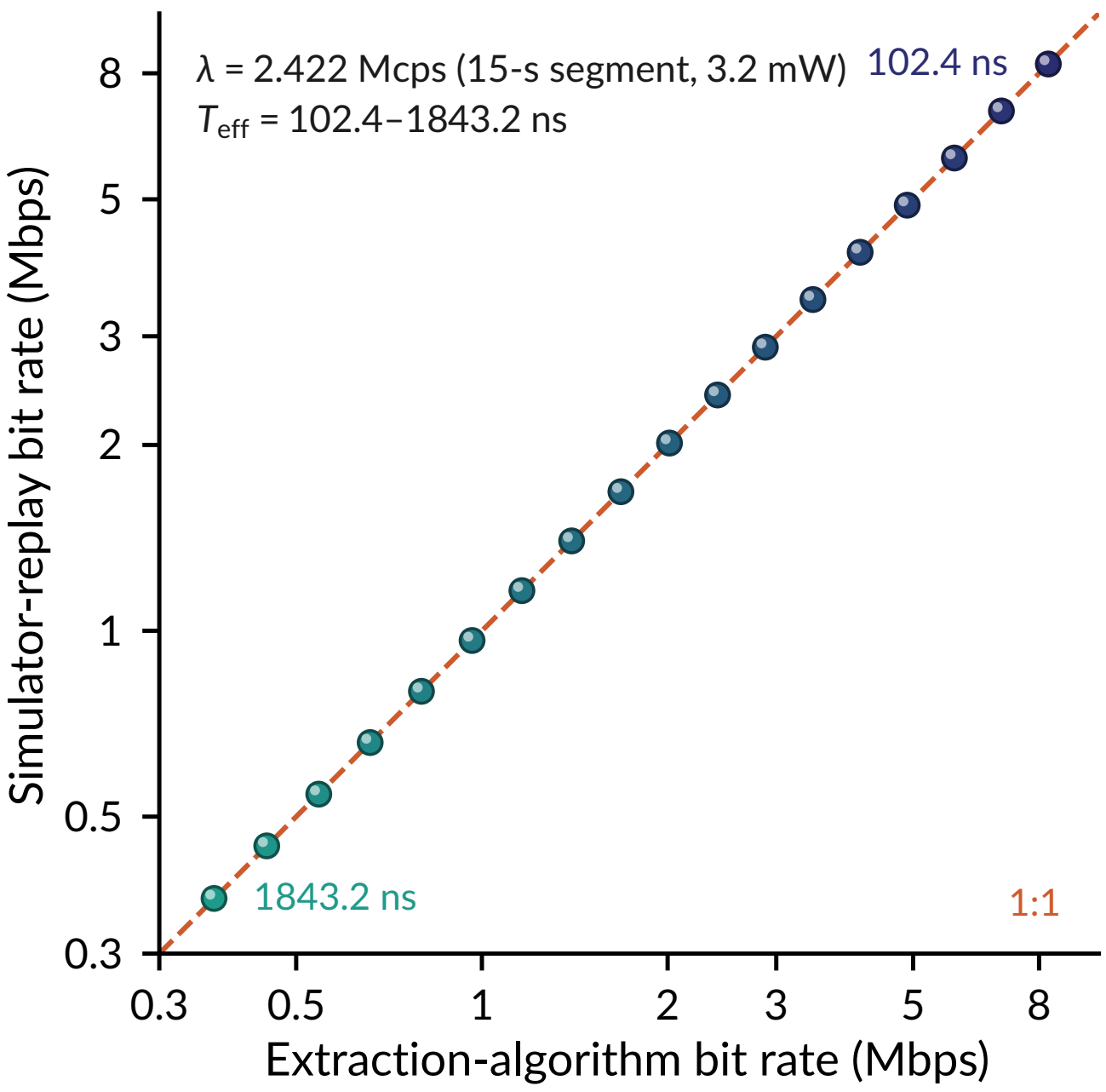


Figure S10. Comparison of the bit generation rates obtained using the extraction algorithm and simulator replay for the same measured coincidence stream. The 15-s high-pump-power acquisition has a dead-time-corrected coincidence-rate parameter of 2.422 Mcps, with 10 bits generated per accepted extraction pair.

10-bit scans begin at $T_{\mathrm{eff}} = 102.4$ ns, corresponding to the minimum effective-period durations allowed by $\Delta t = 100$ ps for the respective bit numbers. In these scans the bin width is rescaled to $\Delta t = T_{\mathrm{eff}}/2^B$ for periods above the minimum. These fixed-bit scans are used only to compare the measured and simulated protocol performance under identical encoding conditions; the optimization over the physically available bit number $B(T_{\mathrm{eff}})$ is treated separately in Section S8. The results are shown in Figures S11, S12, S13, and S14. For $\Delta t = 100$ ps and $T_{\mathrm{eff}} = 2^B \Delta t$, Table S2 gives the measured bit rates of the complete protocol. The rate is nearly flat over 51.2–409.6 ns at 0.70 mW (peaking at 204.8 ns) and peaks at 102.4 ns at 3.2 mW, the operating point adopted throughout.

Table S2. Measured average bit rate of the complete protocol versus $T_{\mathrm{eff}}$ ($\Delta t = 100$ ps, $B = \log_2(T_{\mathrm{eff}}/\Delta t)$ bits per word, main-text conditioning) for the 1-h data set and the 15-s, 3.2-mW acquisition.

| $T_{\mathrm{eff}}$ (ns), bits | 0.70 mW (Mbps) | 3.2 mW (Mbps) |
| --- | --- | --- |
| 12.8, 7 | – | 6.653 |
| 25.6, 8 | 3.185 | 7.478 |
| 51.2, 9 | 3.537 | 8.114 |
| 102.4, 10 | 3.809 | 8.281 |
| 204.8, 11 | 3.926 | 7.646 |
| 409.6, 12 | 3.758 | 5.869 |

## S7. SETUP EFFICIENCY AND DATA-DRIVEN DETECTED-PAIR-RATE CORRECTION

The conversion from the experimentally detected photon rates to an estimate of the photon-pair rate before optical and detector losses requires both the detection efficiency of each channel and the detector response at finite count rates. In general, the effective detection efficiency depends on frequency, transverse mode, propagation direction, and

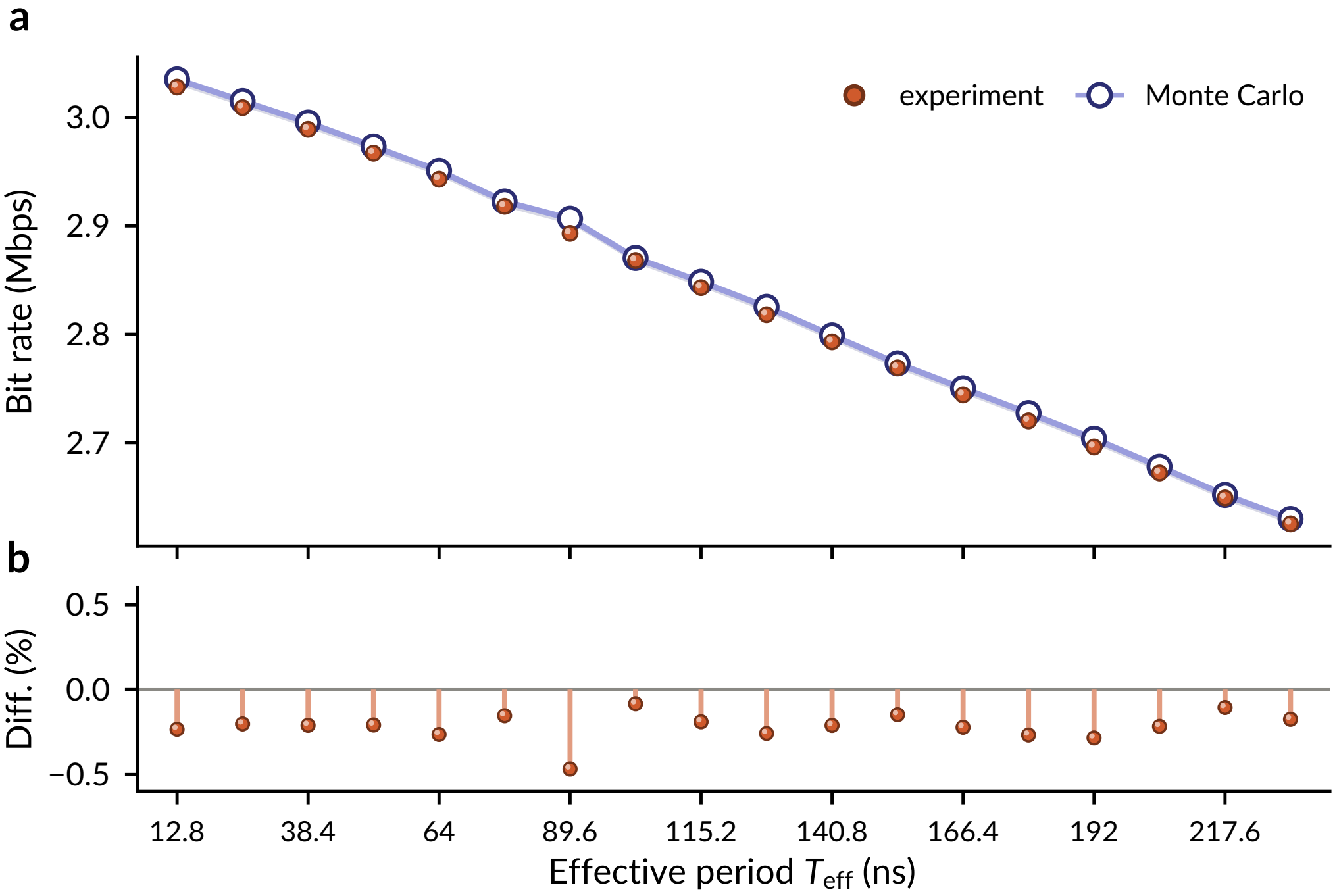


Figure S11. Comparison of the bit generation rates obtained from the measured coincidence stream and an artificially generated Monte Carlo coincidence stream for 7 bits per accepted extraction pair. The experimental measurement duration was 1 min, and the Monte Carlo stream was generated using a coincidence-rate parameter of 0.949 Mcps. (a) Bit rates; (b) relative difference between the experimental and Monte Carlo rates.

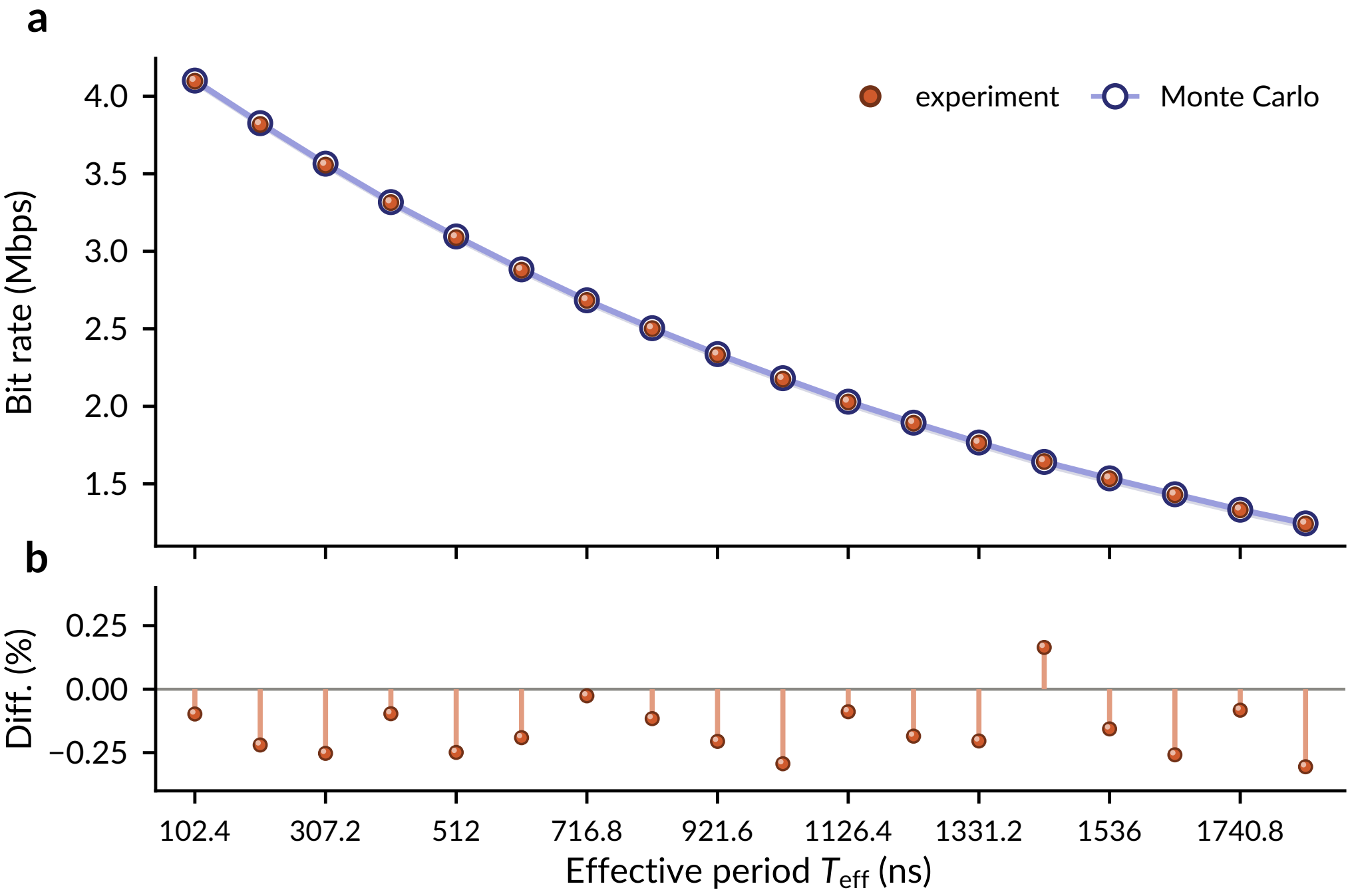


Figure S12. Comparison of the bit generation rates obtained from the measured coincidence stream and an artificially generated Monte Carlo coincidence stream for 10 bits per accepted extraction pair. The experimental measurement duration was 1 min, and the Monte Carlo stream was generated using a coincidence-rate parameter of 0.949 Mcps. (a) Bit rates; (b) relative difference between the experimental and Monte Carlo rates.

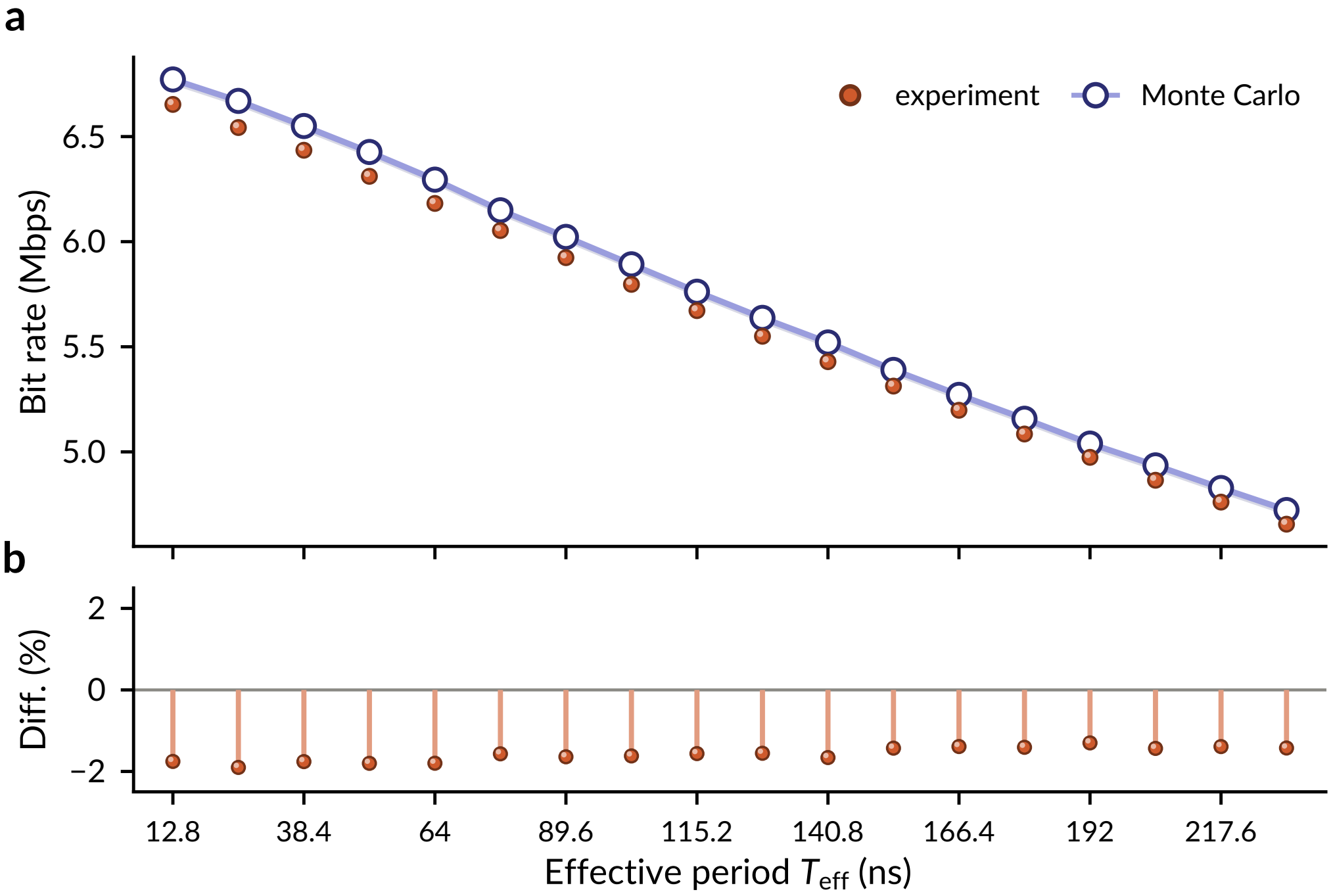


Figure S13. Comparison of the bit generation rates obtained from the measured coincidence stream and an artificially generated Monte Carlo coincidence stream for 7 bits per accepted extraction pair. The experimental measurement duration was 15 s, and the Monte Carlo stream was generated using a coincidence-rate parameter of 2.422 Mcps. (a) Bit rates; (b) relative difference between the experimental and Monte Carlo rates.

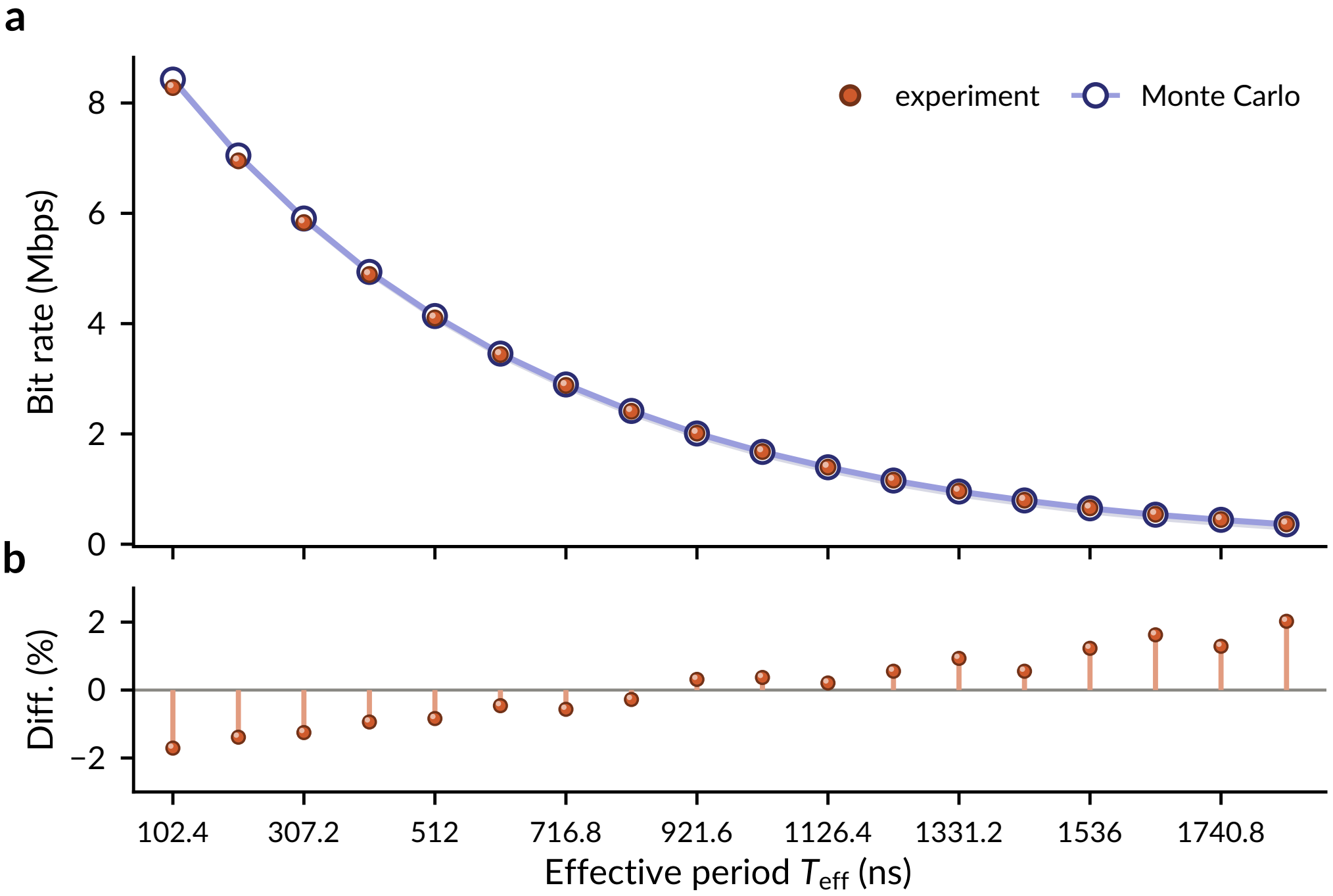


Figure S14. Comparison of the bit generation rates obtained from the measured coincidence stream and an artificially generated Monte Carlo coincidence stream for 10 bits per accepted extraction pair. The experimental measurement duration was 15 s, and the Monte Carlo stream was generated using a coincidence-rate parameter of 2.422 Mcps. (a) Bit rates; (b) relative difference between the experimental and Monte Carlo rates.

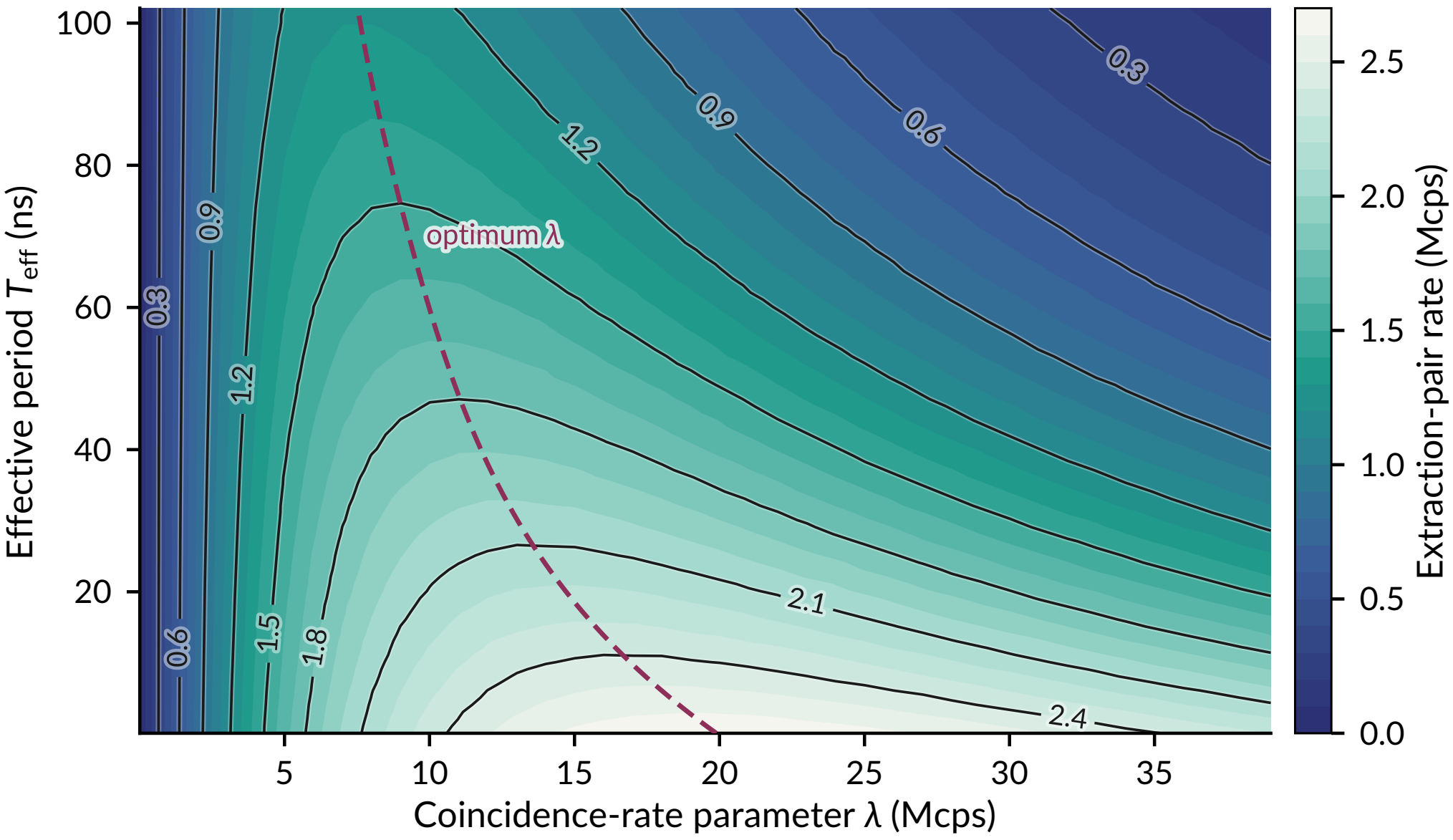


Figure S15. Successful extraction-pair rate as a function of the coincidence-rate parameter $\lambda$ and effective-period duration. The bit rate is obtained by multiplying by the physically allowed value of $B = \lfloor \log_2(T_{\mathrm{eff}}/\Delta t) \rfloor$. The dashed line marks the value of $\lambda$ that maximizes the rate at each $T_{\mathrm{eff}}$ (a fourth-order polynomial fit through the maxima of the individual rows).

polarization:

$$\eta_j = \eta_j(\omega, \mathbf{q}, p), \qquad j \in \{s, i\}. \tag{S27}$$

For a joint spectral-spatial amplitude $\Phi(\mu_s, \mu_i)$, the measured coincidence rate is proportional to

$$C_{\mathrm{meas}} \propto \int d\mu_s \, d\mu_i \, |\Phi(\mu_s, \mu_i)|^2 \eta_s(\mu_s) \eta_i(\mu_i). \tag{S28}$$

For the rate estimates considered here, this mode-dependent detection process is represented by an effective scalar efficiency for each channel. Let $\eta_{T,j}$ denote the optical transmission of channel $j$, and $\eta_{Q,j}$ the detector photon detection efficiency. The effective single-photon detection efficiency is then

$$\eta_j = \eta_{T,j} \eta_{Q,j}. \tag{S29}$$

The nominal transmission factors used to estimate $\eta_{T,j}$ are listed in Table S3. These factors describe the nominal transmission of the optical components together with the estimated fiber-coupling and detector-input losses. Geometrical alignment, numerical-aperture mismatch, and mode-dependent coupling are not treated separately and are therefore included only through the effective scalar approximation. This representative single-arm budget from catalog transmission values includes steering and coupling optics omitted from the main-text setup figure and is applied to both arms despite different filter sets. It only estimates the scale of the optical losses, whose uncertainty is bracketed by the heralding-limit projection in Section S8.

Using the nominal detector photon detection efficiency $\eta_Q \simeq 0.60$ at 810 nm gives

$$\eta_s \simeq \eta_i = 0.6195 \times 0.60 = 0.3717. \tag{S30}$$

## A. Experimental reconstruction of detector live time

The detector blind and live intervals are reconstructed directly from the recorded D1 and D2 timestamps, and the channel-specific detector dead times $\tau_{d,s}$ (D2) and $\tau_{d,i}$ (D1) are estimated from the sustained onset of the corresponding inter-arrival-time distributions. These experimentally reconstructed channel-specific values are used only for the live-time and loss-correction analysis below and are distinct from the effective $D = 26$ ns dead time adopted in the

Table S3. Representative transmission budget of one detection arm (catalog values; the same budget is used for both arms).

| Component | Transmission |
|---|---|
| AC254-200-AB-ML | 0.9826 |
| FELH700 | 0.9754 |
| BB-E03 mirror 1 | 0.996 |
| BB-E03 mirror 2 | 0.996 |
| FBH810-10 | 0.9837 |
| AC254-050-B-ML | 0.9935 |
| MMF coupling | 0.85 |
| MMF connection | 0.90 |
| AC254-030-B | 0.9826 |
| BB1-E03 mirror 1 | 0.996 |
| BB1-E03 mirror 2 | 0.996 |
| AC127-025-B-ML | 0.9935 |
| Detector entrance factor | 0.90 |
| Overall transmission | 0.6195 |

renewal-process and Monte Carlo protocol model. For each detected timestamp $t_{j,k}$, the associated detector-blind interval is represented by

$$\mathcal{D}_{j,k} = [t_{j,k}, t_{j,k} + \tau_{d,j}), \tag{S31}$$

where $j \in \{s, i\}$. The combination of these intervals defines the total experimentally reconstructed blind-time set of detector $j$:

$$\mathcal{D}_j = \bigcup_k \mathcal{D}_{j,k}. \tag{S32}$$

Let $T_{\mathrm{acq}}$ denote the common acquisition duration of the two timestamp streams and let $\mu(\cdot)$ denote the duration of an interval set. The live fraction of detector $j$ is then

$$L_j = 1 - \frac{\mu(\mathcal{D}_j)}{T_{\mathrm{acq}}}, \qquad j \in \{s, i\}. \tag{S33}$$

For coincidence measurements, both detectors must be simultaneously active. The time during which both detectors are live is obtained directly from the overlap of their experimentally reconstructed detector states. The joint-live fraction is therefore

$$L_{si} = 1 - \frac{\mu(\mathcal{D}_s) + \mu(\mathcal{D}_i) - \mu(\mathcal{D}_s \cap \mathcal{D}_i)}{T_{\mathrm{acq}}}. \tag{S34}$$

Equivalently, if $\mathcal{L}_s$ and $\mathcal{L}_i$ denote the live-time sets of the two detectors,

$$L_{si} = \frac{\mu(\mathcal{L}_s \cap \mathcal{L}_i)}{T_{\mathrm{acq}}}. \tag{S35}$$

The detectable single-channel rate before dead-time censoring is consequently obtained from the measured rate as

$$S_{j,0} = \frac{S_{j,\mathrm{meas}}}{L_j}. \tag{S36}$$

The corresponding rate before the effective optical and detector-efficiency losses is

$$S_{j,\mathrm{in}} = \frac{S_{j,\mathrm{meas}}}{L_j \eta_j}. \tag{S37}$$

The quantity $S_{j,\mathrm{in}}$ represents an inferred photon flux before the effective channel losses.

## B. Data-driven accidental and coincidence correction

Correlated photon-pair events are identified after compensation of the fixed delay between the two channels, using the inclusive window

$$|t_{\mathrm{D1}} - t_{\mathrm{D2}}| \leq 1.1 \text{ ns}. \tag{S38}$$

Because the time tags lie on a 100-ps grid, this window admits 23 discrete delay values and corresponds to an effective full width of

$$W = 2.3 \text{ ns}. \tag{S39}$$

The zero-delay coincidence rate contains both correlated photon-pair detections and accidental coincidences:

$$C_{\mathrm{tot,meas}} = C_{\mathrm{pair,meas}} + C_{\mathrm{acc}}. \tag{S40}$$

The accidental contribution is determined directly from the timestamp data by shifting one detector channel by temporal offsets well outside the zero-delay correlation peak and repeating the same coincidence-matching procedure. For $K$ shifted measurements,

$$C_{\mathrm{acc}} = \frac{1}{K} \sum_{k=1}^{K} C(\Delta_k), \tag{S41}$$

where the offsets used in the analysis are

$$\Delta_k \in \{\pm 0.5,\, \pm 1.0,\, \pm 1.5,\, \pm 2.0\}\ \mu\mathrm{s}. \tag{S42}$$

The experimentally observed correlated coincidence rate is therefore

$$C_{\mathrm{pair,meas}} = C_{\mathrm{tot,meas}} - C_{\mathrm{acc}}. \tag{S43}$$

The coincidence-to-accidental ratio quoted in the main text is $\mathrm{CAR} = C_{\mathrm{pair,meas}}/C_{\mathrm{acc}}$, evaluated with the same window and offsets. It is 21.4 for the 60-s interval of Table S4 and 6.35 for the high-pump-power measurement of Table S6.

Since a correlated photon pair can be registered as a coincidence only while both detectors are active, the corresponding coincidence rate before dead-time censoring is

$$C_{\mathrm{pair,0}} = \frac{C_{\mathrm{pair,meas}}}{L_{si}}. \tag{S44}$$

Within the effective scalar-loss model,

$$C_{\mathrm{pair,0}} = R_{\mathrm{pair}} \eta_s \eta_i, \tag{S45}$$

and the inferred photon-pair rate before the effective channel losses is therefore

$$\boxed{R_{\mathrm{pair}} = \frac{C_{\mathrm{tot,meas}} - C_{\mathrm{acc}}}{L_{si} \eta_s \eta_i}.} \tag{S46}$$

Equation (S46) combines three experimentally determined quantities: the zero-delay coincidence rate, the accidental coincidence rate obtained from delayed timestamp windows, and the joint detector live fraction reconstructed from the detector time tags. The remaining conversion to a source-side pair-rate estimate is determined by the effective channel efficiencies $\eta_s$ and $\eta_i$.

The inferred pair rate $R_{\mathrm{pair}}$ is distinct from the effective dead-time-corrected coincidence-rate parameter $\lambda$ introduced in Section S1. The parameter $\lambda$ describes the renewal-process rate of the detected coincidence stream used in the extraction protocol model, whereas $R_{\mathrm{pair}}$ represents an inferred photon-pair rate before the effective optical and detector-efficiency losses.

## C. Experimental loss-corrected rate estimation

The data-driven correction was applied to the first 60 s of run 5 of the nominal 1-h data set, the interval used for the loss-corrected projection in the main text. The subscripts $s$ and $i$ below denote D2 and D1, respectively, and the channel dead times were obtained from the onset of the measured inter-arrival-time histograms. The measured count rates, experimentally determined detector dead times, accidental coincidence rate, and reconstructed detector live fractions are summarized in Table S4.

Table S4. Measured and experimentally reconstructed quantities used for the pair-rate estimation. An effective coincidence window of 2.3 ns was used.

| Quantity | Value |
| --- | --- |
| Acquisition duration | 60.0000 s |
| D2 singles | 3.8977 Mcps |
| D1 singles | 4.6193 Mcps |
| Total zero-delay coincidences | 0.9263 Mcps |
| Accidental coincidences | 0.0414 Mcps |
| Correlated coincidences | 0.8849 Mcps |
| D2 dead time, $\tau_{d,s}$ | 26.75 ns |
| D1 dead time, $\tau_{d,i}$ | 23.25 ns |
| D2 live fraction, $L_s$ | 0.89574 |
| D1 live fraction, $L_i$ | 0.89261 |
| Joint-live fraction, $L_{si}$ | 0.81913 |

Using Equations (S36)–(S46) together with $\eta_T = 0.6195$ and $\eta_Q \simeq 0.60$, the resulting corrected rates are listed in Table S5.

Table S5. Data-driven dead-time- and loss-corrected rates obtained for the nominal operating conditions.

| Quantity | Estimated rate (Mcps) |
| --- | --- |
| D2 singles, dead-time corrected | 4.3514 |
| D1 singles, dead-time corrected | 5.1751 |
| D2 singles, inferred before loss | 11.71 |
| D1 singles, inferred before loss | 13.92 |
| Correlated coincidences, measured | 0.8849 |
| Correlated coincidences, dead-time corrected | 1.0802 |
| Inferred pair rate, $R_{\mathrm{pair}}$ | 7.82 |

The experimentally observed difference between the D1 and D2 single-count rates is retained directly in the channel-specific correction; no additional decomposition of the single-channel rates is assumed.

Within the nominal efficiency model, the dead-time-corrected correlated coincidences account for $C_{\mathrm{pair},0}/\eta = 2.906$ Mcps of the detections in each channel, so that 33% of the dead-time-corrected D2 detections and 44% of the D1 detections have no detected partner. Such unheralded detections are expected from spectral and spatial partner loss with the broadband pump and the 100-$\mu$m multimode collection fibers, and from pump-induced light; the measured dark counts, below 1.5 kcps per channel, are negligible. In the opposite limit, all unpaired detections are attributed to partner loss. The heralding efficiencies are then $C_{\mathrm{pair},0}/S_{i,0} = 0.209$ for the D2 arm and $C_{\mathrm{pair},0}/S_{s,0} = 0.248$ for the D1 arm, and the inferred pair rate becomes $R_{\mathrm{pair}}^{\mathrm{H}} = S_{s,0}S_{i,0}/C_{\mathrm{pair},0} = 20.85$ Mcps. Both estimates are carried through the rate projection in Section S8.

## D. High-pump-power loss-corrected rate estimation

The same data-driven correction procedure was applied to the high-pump-power measurement obtained at a pump power of 3.2 mW. The measured count rates, experimentally determined detector dead times, accidental coincidence rate, and reconstructed detector live fractions are summarized in Table S6.

Using the same optical-transmission and detector-efficiency model as for the nominal-power measurement, the resulting corrected rates are listed in Table S7.

Table S6. Measured and experimentally reconstructed quantities used for the high-pump-power pair-rate estimation. An effective coincidence window of 2.3 ns was used.

| Quantity | Value |
| --- | --- |
| Acquisition duration | 15.0000 s |
| D2 singles | 13.9088 Mcps |
| D1 singles | 9.6844 Mcps |
| Total zero-delay coincidences | 2.2782 Mcps |
| Accidental coincidences | 0.3098 Mcps |
| Correlated coincidences | 1.9684 Mcps |
| D2 dead time, $\tau_{d,s}$ | 26.75 ns |
| D1 dead time, $\tau_{d,i}$ | 23.25 ns |
| D2 live fraction, $L_s$ | 0.62794 |
| D1 live fraction, $L_i$ | 0.77484 |
| Joint-live fraction, $L_{si}$ | 0.52332 |

Table S7. Data-driven dead-time- and loss-corrected rates obtained under high-pump-power operating conditions.

| Quantity | Estimated rate (Mcps) |
| --- | --- |
| D2 singles, dead-time corrected | 22.1499 |
| D1 singles, dead-time corrected | 12.4986 |
| D2 singles, inferred before loss | 59.59 |
| D1 singles, inferred before loss | 33.63 |
| Correlated coincidences, measured | 1.9684 |
| Correlated coincidences, dead-time corrected | 3.7613 |
| Inferred pair rate, $R_{\text{pair}}$ | 27.22 |

The inferred photon-pair rate therefore increases from $R_{\text{pair}} = 7.82$ Mcps under the nominal operating conditions to 27.22 Mcps at the higher pump power. In the heralding limit defined above, the corresponding high-power pair rate is 73.6 Mcps.

## S8. LOSS-CORRECTED RATE PROJECTION

The loss-corrected rate projection must use a bit number consistent with the available time bins:

$$B(T_{\text{eff}}) = \left\lfloor \log_2 \left( \frac{T_{\text{eff}}}{\Delta t} \right) \right\rfloor . \tag{S47}$$

For a fixed bit number $B$, the minimum effective period is

$$T_{\text{eff}}^{\text{min}} = 2^B \Delta t. \tag{S48}$$

The optimization is therefore discrete in $B$ and must not hold $B$ fixed while scanning values of $T_{\text{eff}}$ that contain fewer than $2^B$ complete bins.

For the loss-corrected projections, the inferred source-side pair rate $R_{\text{pair}}$ is used as the pre-dead-time Poisson arrival-rate parameter supplied to the event-driven Monte Carlo model under the hypothetical unit-detection-efficiency condition. The effective nonparalyzable detector dead time remains fixed at $D = 26$ ns in the simulation. Thus, the loss correction removes the estimated optical and photon detection-efficiency losses, but does not remove the experimentally adopted detector dead-time limitation.

For the nominal-efficiency pair rate of 7.82 Mcps, the extraction-pair rate increases as the effective-period duration is reduced, reaching 2.0976 Mcps at $T_{\text{eff}} = 3.2$ ns. The maximum random bit generation rate, however, is 15.24 Mbps at $T_{\text{eff}} = 25.6$ ns, corresponding to 8 bits per accepted extraction pair, closely followed by 15.16 Mbps with 9 bits. In the heralding limit, the maximum is 16.16 Mbps at $T_{\text{eff}} = 12.8$ ns with 7 bits per accepted extraction pair. The standard deviations over the 15 runs are at most 0.02 Mbps.

For comparison, the loss-corrected high-pump-power pair rate of $R_{\text{pair}} = 27.22$ Mcps was used as the input to the same event-driven Monte Carlo model. The resulting bit-rate projection is summarized in Table S9.

Table S8. Loss-corrected rate projection for $\Delta t = 100$ ps under the nominal operating conditions. The second to fourth columns use the nominal-efficiency pair rate $R_{\text{pair}} = 7.82$ Mcps, and the last column the heralding-limit pair rate of 20.85 Mcps. Rates are mean ± standard deviation over 15 independent simulation runs.

| Bits per accepted event | $T_{\text{eff}}^{\text{min}}$ (ns) | Bit rate (Mbps) | Extraction-pair rate (Mcps) | Bit rate, heralding limit (Mbps) |
|---|---|---|---|---|
| 5 | 3.2 | $10.49 \pm 0.01$ | 2.0976 | $12.90 \pm 0.01$ |
| 6 | 6.4 | $12.41 \pm 0.01$ | 2.0687 | $14.94 \pm 0.01$ |
| 7 | 12.8 | $14.10 \pm 0.01$ | 2.0144 | $16.16 \pm 0.02$ |
| 8 | 25.6 | $15.24 \pm 0.01$ | 1.9044 | $15.82 \pm 0.01$ |
| 9 | 51.2 | $15.16 \pm 0.02$ | 1.6840 | $12.72 \pm 0.02$ |
| 10 | 102.4 | $12.83 \pm 0.01$ | 1.2830 | $6.79 \pm 0.01$ |
| 11 | 204.8 | $8.04 \pm 0.01$ | 0.7310 | $1.50 \pm 0.01$ |

Table S9. Loss-corrected rate projection for $\Delta t = 100$ ps under high-pump-power conditions. The second to fourth columns use the nominal-efficiency pair rate $R_{\text{pair}} = 27.22$ Mcps, and the last column the heralding-limit pair rate of 73.6 Mcps. Rates are mean ± standard deviation over 15 independent simulation runs.

| Bits per accepted event | $T_{\text{eff}}^{\text{min}}$ (ns) | Bit rate (Mbps) | Extraction-pair rate (Mcps) | Bit rate, heralding limit (Mbps) |
|---|---|---|---|---|
| 5 | 3.2 | $12.38 \pm 0.01$ | 2.4759 | $6.54 \pm 0.01$ |
| 6 | 6.4 | $14.15 \pm 0.01$ | 2.3584 | $6.89 \pm 0.02$ |
| 7 | 12.8 | $14.97 \pm 0.02$ | 2.1386 | $6.12 \pm 0.02$ |
| 8 | 25.6 | $13.93 \pm 0.02$ | 1.7418 | $3.86 \pm 0.01$ |
| 9 | 51.2 | $10.05 \pm 0.02$ | 1.1171 | $1.12 \pm 0.01$ |
| 10 | 102.4 | $4.20 \pm 0.01$ | 0.4203 | $0.06 \pm 0.00$ |
| 11 | 204.8 | $0.52 \pm 0.00$ | 0.0471 | $< 0.01$ |

For the high-pump-power pair rate of 27.22 Mcps, the maximum random bit generation rate is 14.97 Mbps at $T_{\text{eff}} = 12.8$ ns, corresponding to 7 bits per accepted extraction pair. In the heralding limit, the pair rate of 73.6 Mcps keeps the detectors close to saturation, and the maximum falls to 6.89 Mbps at $T_{\text{eff}} = 6.4$ ns. The standard deviations over the 15 runs are at most 0.02 Mbps.

Despite the increase of the inferred pair rate from 7.82 Mcps to 27.22 Mcps, the optimized projected bit rate changes only from 15.24 Mbps to 14.97 Mbps for these two evaluated source-rate conditions. This limited difference indicates that detector dead time strongly constrains the projected bit rate in this regime, although an intermediate source rate could in principle yield a higher optimum.

## S9. CAR-DEPENDENT ENTROPY ESTIMATE

This section details the model-based estimate $h = (1 - f_{\text{w}})H_{\text{min}}$ used in the main text, which is not a security proof. The model assumes that (a) the devices are trusted and the words formed by genuine pairs are independent and identically distributed with the min-entropy $H_{\text{min}}$ of the trusted-device bound; (b) each coincidence is accidental with probability $f_{\text{acc}} = 1/(1 + \text{CAR})$, independently of the other coincidences and of their arrival times; (c) the adversary knows only the detection times and protocol roles of all accidental coincidences; and (d) the coincidence stream is stationary. Assumption (b) is an idealization, because accidental coincidences are formed from the same detections as the genuine ones and share their dead times. The independence in (a) is supported, but not proven, by the absence of significant serial correlation (main text), and departures from (d) are examined below (Figure S16).

Each word encodes the arrival time of the extraction pair relative to the anchor, modulo $T_{\text{eff}}$. In case (i), both pairs are genuine, with probability $(1 - f_{\text{acc}})^2$. In case (ii), only the anchor is accidental. The reference is known, but the genuine pair arrives uniformly within the accepted period. In case (iii), only the extraction pair is accidental. Its time is known, but not that of the genuine anchor, to which the periods are referenced. In case (iv), both pairs are accidental and the word is known. To leading order in $f_{\text{acc}}$, a word is therefore known to the adversary with probability

$$f_{\text{w}} = f_{\text{acc}}^2, \tag{S49}$$

whereas the fraction of words formed by two genuine pairs is $(1 - f_{\mathrm{acc}})^2$, 0.91 at the nominal CAR. The role of each accidental coincidence (anchor or extraction pair) and the corresponding word index depend on unknown genuine pair times. Granting the adversary this information is conservative.

In cases (i)–(iii), uniformity for the adversary requires that no other known event constrain the unknown arrival time. A second accidental coincidence can end the preceding attempt, anchor the next, or be ignored within $T_{\mathrm{FG}}$. If this confines the unknown pair to a known interval shorter than a few effective periods, part of the word is revealed. Such configurations occur with probability of order $f_{\mathrm{acc}}^2$, as in case (iv), and are omitted from $f_{\mathrm{w}} = f_{\mathrm{acc}}^2$. As an allowance for them, the estimate is also quoted with $f_{\mathrm{w}} = 2f_{\mathrm{acc}}^2$, which gives $h = 9.950$, 9.822, and 9.534 bits per word at 0.70, 1.5, and 3.2 mW, respectively, compared with 9.970, 9.906, and 9.717 for $f_{\mathrm{w}} = f_{\mathrm{acc}}^2$.

Additional accidental events in $T_{\mathrm{STT}}$, the candidate period, or $T_{\mathrm{ETT}}$ terminate the attempt independently of the trusted candidate time, without biasing the accepted words. Since most accidental coincidences arise randomly from unpaired SPDC photons, treating them all as known is conservative. Light injected at a different inter-detector delay forms no coincidences by itself but increases single-count rates, accidental coincidences, and dead-time losses. The lower CAR enters $f_{\mathrm{acc}}$. Adversaries who reproduce the pair delay or control the source or detectors are outside the model.

**Single word.** For an adversary who must guess one word in isolation, the guessing probability is bounded by

$$p_{\mathrm{guess}} \leq (1 - f_{\mathrm{w}})\, 2^{-H_{\mathrm{min}}} + f_{\mathrm{w}}, \tag{S50}$$

which gives $-\log_2 p_{\mathrm{guess}} = 8.38$ bits per word for the nominal CAR of 21.3, 6.73 bits per word at 1.5 mW, and 5.67 bits per word at 3.2 mW. This single-shot value is the relevant quantity when words are used individually, that is, for the raw output without an extractor.

**Blocks of words.** For a block of $n$ words used with a seeded extractor, the relevant quantity is the smooth min-entropy of the block. With trusted words independent and identically distributed with min-entropy $H_{\mathrm{min}}$ per word, and $K$ words known to the adversary, the min-entropy of the block is at least $(n - K)H_{\mathrm{min}}$. $K$ follows a binomial distribution with mean $nf_{\mathrm{w}}$, and the Chernoff bound gives $K \leq nf_{\mathrm{w}} + \sqrt{3nf_{\mathrm{w}} \ln(1/\varepsilon)}$ except with probability $\varepsilon$. For the 1-h data set ($n = 1.37 \times 10^9$ words) and $\varepsilon = 10^{-10}$, the correction term is $1.4 \times 10^4$ words, 0.5% of $nf_{\mathrm{w}}$ and $10^{-5}$ of $n$, so that the finite-size correction to the estimate is negligible.

Table S10 lists the estimate for the six 10-min runs of the nominal data set, and Table S11 the minimum CAR required for a given extractable min-entropy per word. Here $H_{\mathrm{min}} = 9.9902$ bits per word, the trusted-device bound of the 1-h output with Bonferroni correction (main text).

Table S10. CAR-dependent estimate of the extractable min-entropy per word, $h = (1 - f_{\mathrm{w}})H_{\mathrm{min}}$, for the six 10-min runs of the nominal data set (rounded to the nearest digit).

| Run | CAR | $f_{\mathrm{acc}}$ | $f_{\mathrm{w}}$ | $h$ (bits/word) |
| --- | --- | --- | --- | --- |
| 1 | 23.14 | 0.041 | 0.0017 | 9.973 |
| 2 | 21.62 | 0.044 | 0.0020 | 9.971 |
| 3 | 20.16 | 0.047 | 0.0022 | 9.968 |
| 4 | 19.41 | 0.049 | 0.0024 | 9.966 |
| 5 | 21.60 | 0.044 | 0.0020 | 9.971 |
| 6 | 21.87 | 0.044 | 0.0019 | 9.971 |
| Mean | 21.3 | 0.045 | 0.0020 | 9.970 |

Table S11. Minimum CAR required for a given estimated extractable min-entropy per word $h^*$, from $(1 - f_{\mathrm{acc}}^2)H_{\mathrm{min}} \geq h^*$ (leading order) and from $(1 - 2f_{\mathrm{acc}}^2)H_{\mathrm{min}} \geq h^*$ (doubled $f_{\mathrm{w}}$).

| $h^*$ (bits/word) | $f_{\mathrm{acc}}$ (max) | CAR (min) | CAR (min), doubled $f_{\mathrm{w}}$ |
| --- | --- | --- | --- |
| 9.9 | 0.095 | 9.6 | 13.9 |
| 9.5 | 0.221 | 3.6 | 5.4 |
| 9.0 | 0.314 | 2.2 | 3.5 |

Figure S16 shows the CAR evaluated in 10-s windows of the six nominal runs, with the same coincidence window and accidental estimate as in the main text. The statistical uncertainty of a single 10-s value is about 0.07% (median relative standard error), so the variation in Figure S16 reflects changes of the source and detection conditions within

and between the runs. Over the 360 windows, the CAR was $21.3 \pm 1.5$ (mean $\pm$ standard deviation), between 17.6 and 24.4, with the lowest values in runs 3 and 4; the estimate $h$ stays between 9.961 and 9.974 bits per word. Because the runs were recorded at different times of the day, the horizontal axis of Figure S16 is the accumulated acquisition time, and no drift rate is derived from it.

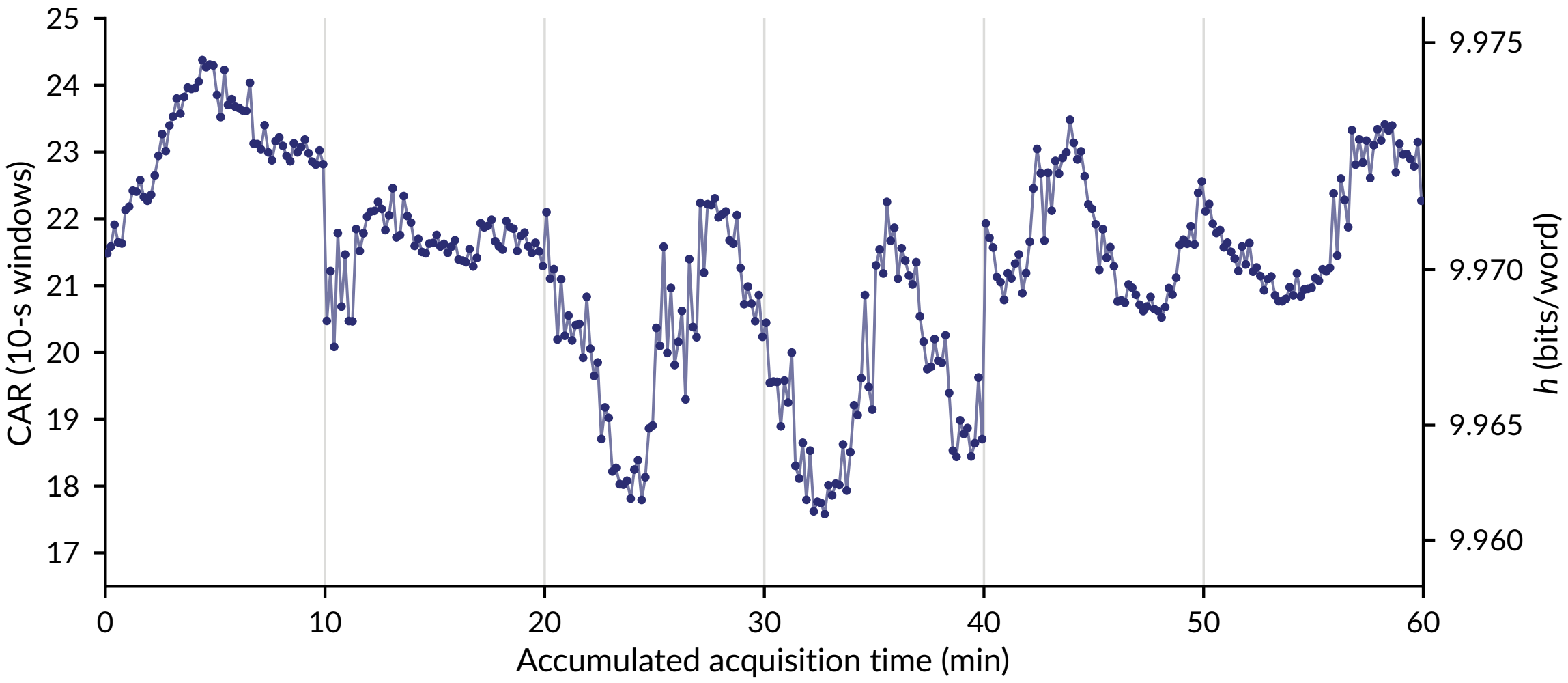


Figure S16. CAR in 10-s windows of the six 10-min runs of the nominal data set (runs separated by gray lines; the horizontal axis is the accumulated acquisition time). The right axis gives the corresponding estimate of the extractable min-entropy per word, $h = (1 - f_{\mathrm{acc}}^2)H_{\mathrm{min}}$ with $H_{\mathrm{min}} = 9.9902$ bits per word.

## A. Dependence on the coincidence window

The CAR, and with it the estimate $h$, depends on the coincidence window, because the accidental rate is proportional to the window width whereas the genuine pairs are confined to the delay peak. Table S12 lists the CAR and $h$ for half-widths $w$ between 0.2 and 1.5 ns, evaluated on the 60-s nominal interval of Table S4 and on the 3.2-mW acquisition with the same delay compensation and accidental estimate as above; no output bits were regenerated for the other windows. The accidental-subtracted delay peak has a full width at half maximum of 0.52 ns (nominal) and 0.62 ns (3.2 mW), with tails that are wider than those of a Gaussian of the same width; at the nominal power the peak lies 0.2 ns from the center of the window. Narrower windows raise $h$ only slightly, by less than 0.02 bits per word at the nominal power and by up to 0.16 bits per word at 3.2 mW, at the cost of detected pairs, so that the product of the retained pair fraction and $h$ is not improved by narrowing the window. The window $w = 1.1$ ns is used for all results of this work.

Table S12. CAR and CAR-dependent estimate $h = (1 - f_{\mathrm{w}})H_{\mathrm{min}}$ as a function of the coincidence half-width $w$ (criterion $|t_{\mathrm{D1}} - t_{\mathrm{D2}}| \leq w$ on the 100-ps grid), with $H_{\mathrm{min}} = 9.9902$ bits per word (nominal) and 9.9006 bits per word (3.2 mW). The retained fraction is the accidental-subtracted coincidence rate relative to $w = 1.1$ ns.

| | | 0.70 mW | | | 3.2 mW | | |
|---|---|---|---|---|---|---|---|
| $w$ (ns) | Delay values | Retained | CAR | $h$ | Retained | CAR | $h$ |
| 0.2 | 5 | 0.594 | 58.4 | 9.987 | 0.614 | 17.9 | 9.873 |
| 0.3 | 7 | 0.759 | 53.3 | 9.987 | 0.761 | 15.9 | 9.866 |
| 0.4 | 9 | 0.867 | 47.3 | 9.986 | 0.856 | 13.9 | 9.856 |
| 0.5 | 11 | 0.929 | 41.5 | 9.985 | 0.913 | 12.1 | 9.843 |
| 0.6 | 13 | 0.961 | 36.3 | 9.983 | 0.947 | 10.6 | 9.827 |
| 0.8 | 17 | 0.987 | 28.5 | 9.979 | 0.980 | 8.42 | 9.789 |
| 1.0 | 21 | 0.997 | 23.3 | 9.973 | 0.995 | 6.92 | 9.743 |
| 1.1 | 23 | 1.000 | 21.4 | 9.970 | 1.000 | 6.35 | 9.717 |
| 1.3 | 27 | 1.003 | 18.3 | 9.963 | 1.007 | 5.45 | 9.663 |
| 1.5 | 31 | 1.005 | 15.9 | 9.955 | 1.011 | 4.76 | 9.602 |

## B. CAR at three pump powers

Two-arm acquisitions with the same setup ($\approx 24$ °C crystal temperature, QO-TDCC8 time tagger, 100-ps grid) at 1.5 mW (seven acquisitions) and 3.2 mW (the main-text high-power acquisition) were analyzed alongside the six nominal 0.70-mW runs. Rates and CAR were evaluated over the first 60 s (or the full record when shorter) using the main-text accidental estimate and a 1.1-ns coincidence half-width. Channel-delay compensation was 1.1 ns at 0.70 and 3.2 mW and 0.9–1.0 ns (from the coincidence peak) at 1.5 mW. The 60-s nominal values differ slightly from the full-run values in Table S10. Using the main-text QRNG protocol, output statistics were evaluated on equal $1.3 \times 10^6$-word samples (rates in Table S13; per-acquisition statistics in Table S14).

The CAR follows the inverse dependence on pump power expected when the coincidences scale linearly and the accidental coincidences quadratically with the single-count rates: from the nominal value, 9.8 is predicted at 1.5 mW, compared with the measured $9.9 \pm 0.4$. The 3.2-mW acquisition was recorded in a separate session with a different alignment; this, together with the stronger dead-time saturation and the correlation between the dead times of the two detectors at these count rates, places its CAR of 6.35 above the inverse-power expectation of 4.6. In all acquisitions, the accidental rate from the shifted channels agrees with $S_{\mathrm{D1}} S_{\mathrm{D2}} \tau_c$ ($\tau_c = 2.3$ ns) to within 0.5%, confirming that the accidental floor consists of uncorrelated detections.

Across this CAR range, the average absolute bit bias (197–450 ppm), 1024-bin $\chi^2$ $p$-values (0.026–0.89), and Bonferroni-corrected word min-entropy bounds (9.69–9.72 bits per word, limited by the $1.3 \times 10^6$-word sample) show no statistically significant CAR dependence, while $h$ decreases only slightly with accidental fraction (Figure S17). To isolate the CAR effect, Figure S17 evaluates $h$ with the common 1-h trusted-device bound $H_{\min} = 9.9902$ bits per word ($h = 9.80$ bits per word at 3.2 mW). The 3.2-mW output itself, evaluated with its 15-s bound $H_{\min} \geq 9.9006$ bits per word, gives 9.71 bits per word (Table S14 and main text); the difference from 9.80 reflects the smaller 3.2-mW sample rather than the CAR.

Table S13. Single-count rates $S_{\mathrm{D1}}$, $S_{\mathrm{D2}}$, coincidence rate $C$, accidental rate $A$ (all in Mcps), CAR, and two-arm Klyshko efficiency $\eta_{\mathrm{K}} = 2C/(S_{\mathrm{D1}} + S_{\mathrm{D2}})$, computed from the raw coincidence rate without accidental subtraction as in the main text, for the three pump powers (mean $\pm$ standard deviation over the acquisitions), together with the CAR predicted from the 0.70-mW value for an inverse dependence on pump power.

| Pump (mW) | Acq. | $S_{\mathrm{D1}}$ | $S_{\mathrm{D2}}$ | $C$ | $A$ | CAR | CAR $\propto 1/P$ | $\eta_{\mathrm{K}}$ (%) |
|---|---|---|---|---|---|---|---|---|
| 0.70 | 6 | $4.52 \pm 0.20$ | $3.67 \pm 0.20$ | $0.842 \pm 0.070$ | 0.0382 | $21.1 \pm 0.8$ | – | $20.6 \pm 0.9$ |
| 1.5 | 7 | $9.01 \pm 0.19$ | $7.14 \pm 0.20$ | $1.613 \pm 0.061$ | 0.148 | $9.9 \pm 0.4$ | 9.8 | $20.0 \pm 0.6$ |
| 3.2 | 1 | 9.68 | 13.91 | 2.278 | 0.310 | 6.35 | 4.6 | 19.3 |

Table S14. Output statistics of each acquisition: CAR (first 60 s or full record if shorter), average absolute bit bias, 1024-bin $\chi^2$ $p$-value, Bonferroni-corrected word min-entropy bound (equal samples of $1.3 \times 10^6$ words), CAR-dependent estimate $h = (1 - f_{\mathrm{w}})H_{\min}$, raw rate $R$, and estimated extractable rate $R\,h/10$. At 0.70 and 1.5 mW, the bound $H_{\min} = 9.9902$ bits per word of the 1-h data set is used. At 3.2 mW, $H_{\min} = 9.9006$ bits per word (15-s output); 9.9902 gives 9.80 bits per word (Figure S17) and 8.12 Mbps. Runs follow acquisition order at each power. Values are rounded to the nearest digit except at 3.2 mW (rounded down); summary values in the main text are rounded down.

| Pump (mW) | Run | CAR | $\lvert b\rvert$ (ppm) | $p$ | $H_{\min}$ (bits) | $h$ (bits) | Raw (Mbps) | Extr. (Mbps) |
|---|---|---|---|---|---|---|---|---|
| 0.70 | 1 | 21.7 | 285 | 0.69 | 9.720 | 9.97 | 3.31 | 3.31 |
| 0.70 | 2 | 20.9 | 348 | 0.28 | 9.715 | 9.97 | 3.59 | 3.58 |
| 0.70 | 3 | 21.0 | 280 | 0.66 | 9.691 | 9.97 | 3.81 | 3.80 |
| 0.70 | 4 | 19.6 | 254 | 0.69 | 9.703 | 9.97 | 3.85 | 3.84 |
| 0.70 | 5 | 21.4 | 259 | 0.16 | 9.693 | 9.97 | 4.10 | 4.09 |
| 0.70 | 6 | 21.9 | 353 | 0.22 | 9.713 | 9.97 | 3.94 | 3.93 |
| 1.50 | 1 | 10.2 | 418 | 0.86 | 9.719 | 9.91 | 6.43 | 6.37 |
| 1.50 | 2 | 10.6 | 295 | 0.74 | 9.688 | 9.92 | 6.41 | 6.35 |
| 1.50 | 3 | 9.8 | 269 | 0.53 | 9.712 | 9.90 | 6.60 | 6.54 |
| 1.50 | 4 | 9.9 | 260 | 0.89 | 9.713 | 9.91 | 6.74 | 6.68 |
| 1.50 | 5 | 9.8 | 450 | 0.026 | 9.697 | 9.90 | 6.65 | 6.59 |
| 1.50 | 6 | 9.1 | 359 | 0.44 | 9.720 | 9.89 | 6.23 | 6.16 |
| 1.50 | 7 | 9.8 | 197 | 0.83 | 9.710 | 9.90 | 6.31 | 6.25 |
| 3.20 | 1 | 6.35 | 322 | 0.36 | 9.720 | 9.71 | 8.28 | 8.04 |

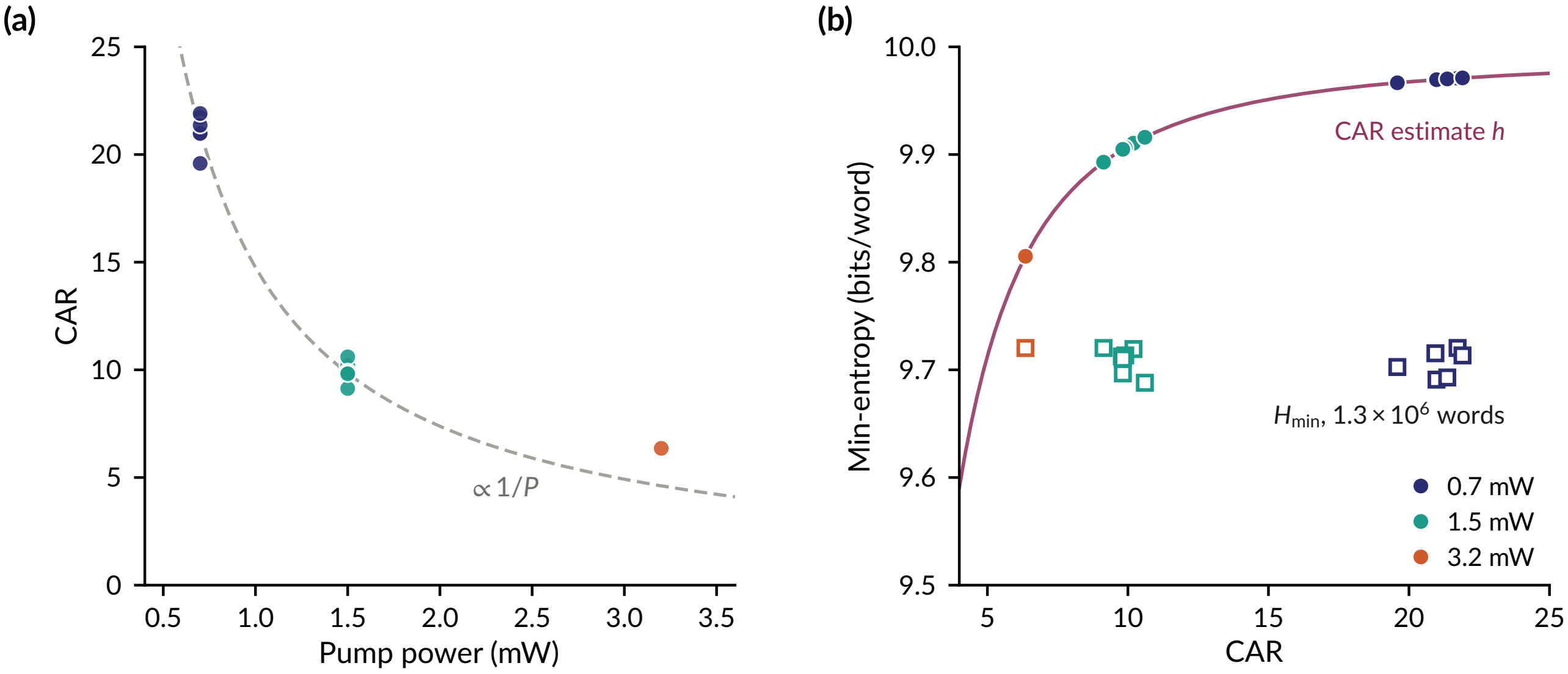


Figure S17. (a) CAR of the individual acquisitions versus pump power; the dashed line is the inverse dependence anchored at the mean 0.70-mW value. (b) Bonferroni-corrected word min-entropy bound of $1.3 \times 10^6$-word samples (open squares) and CAR-dependent estimate $h$ (filled circles) versus CAR; the solid line is $h = [1 - (1 + \mathrm{CAR})^{-2}]H_{\mathrm{min}}$ with $H_{\mathrm{min}} = 9.9902$ bits per word.

---


\end{document}